\documentclass[11pt,a4paper]{article}
\usepackage{amsmath,graphicx,tikz,array,booktabs,tabularx,caption}
\usepackage[hidelinks]{hyperref}
\usepackage{xcolor}
\usepackage{hyperref}

\hypersetup{
	colorlinks=true,
	linkcolor=blue,
	citecolor=blue,
	urlcolor=blue,
	pdftitle={Modelling deformable particles in the discrete element method: A critical review and perspectives},
	pdfauthor={Y. T. Feng}
}

\newcolumntype{L}{>{\raggedright\arraybackslash}X}
\newcommand{\reviewtable}{\centering\small\setlength{\tabcolsep}{4pt}\renewcommand{\arraystretch}{1.15}}
\newcommand{\vect}[1]{\mathbf{#1}}
\newcommand{\dd}{\,\mathrm{d}}
\newcommand{\trans}{^{\mathsf T}}
\begin{document}
\thispagestyle{plain}
\begin{center}
{\Large\bfseries Modelling deformable particles in the discrete element method:\\[3pt]
A critical review and perspectives\par}
\vspace{6pt}
{\large Y.\,T. Feng\par}
{\small\itshape Faculty of Science and Engineering, Swansea University, Bay Campus,\\
Swansea SA1 8EN, United Kingdom\par}
\end{center}

\begin{abstract}
The discrete element method (DEM) owes much of its efficiency to the assumption of rigid particles and the independent evaluation of pairwise contact forces. In powder compaction, the flow of soft particles and the calendering of battery electrodes, the deformation of individual particles cannot be neglected. Methods proposed for extending DEM to deformable particles are reviewed. They are classified according to how the deformation of a grain is represented: by a continuum description of each grain, which also provides reference solutions, by interaction laws accounting for the other loads on a particle, or by additional kinematic freedom in the form of homogeneous strain, generalised modes, bonded networks or shape energies. The last two are the principal extensions of conventional DEM, and they are closely related: eliminating the internal variables of an elastic particle in equilibrium yields a law coupling its existing contacts, although such a law need not retain the information required to locate a new contact. The methods are assessed against the information required for a specified prediction, and their advantages and limitations are summarised as a guide to the choice of description. The evidence concerns mainly the forces at existing contacts, often with calibrated parameters. Agreement with the force required to compress a particle gives little indication of the accuracy of its predicted lateral expansion, and no comparison of the methods was found for the closure at which a prescribed lateral clearance is first taken up. Outstanding problems are identified, and a benchmark for this first contact is proposed.

\end{abstract}

\section{Granular systems, DEM and particle deformation}
\label{sec:granular}

\subsection{Numerical modelling of granular systems}

Granular materials are handled on a very large scale in many branches of industry. Sand, gravel, ores, cereal grains and powders are familiar examples, and the processes to which they are subjected in nature and in engineering practice are equally diverse~\cite{Zhu2008}.

An important feature of a granular material is that solid-like and fluid-like behaviour may coexist in different regions of the same problem, separated by regions of transition which may themselves be extensive. The positions and extent of these regions may change dynamically as the process evolves. Under quite ordinary circumstances, a substantial part of the material may flow whilst the remainder sustains a shear stress with very little movement. In a more dilute region of the same flow, momentum may be transferred mainly by successive collisions between individual grains.

Arching adds a further complexity, since its outcome may be governed by a few individual grains. Whether an arch across the outlet of a silo or hopper can be maintained, and hence whether the discharge is interrupted, may depend on the positions and shapes of these grains, the friction at their contacts and the loads transmitted to them by the surrounding material. On the removal of one of them, the arrangement of its neighbours, and hence the manner in which the load is transmitted, may change completely. In other problems it is the gradual accumulation of small irreversible movements at many contacts which is of interest. The extent to which the individual grains have to be distinguished in modelling such processes therefore depends on the phenomenon of interest.

Where the relative motion of the grains is of primary concern, an effective numerical procedure has to meet several requirements. It should accommodate differences in size and shape, arbitrarily large translations and rotations, and repeated changes of neighbours. It should permit a grain to be in simultaneous contact with several others and allow for the work done and energy dissipated at their contacts.

The number of particles involved is a further consideration, often overriding in practice. A cubic metre of material consisting of spheres of diameter 1~mm at a solid fraction of 0.6 contains approximately $1.15\times10^9$ spheres. At the same solid fraction, reducing the diameter to 0.1~mm increases this number a thousandfold.

The discrete element method (DEM)~\cite{Cundall1979} has proved well suited to these requirements. Much of its computational advantage can be attributed to three simplifications. First, the position and orientation of a rigid grain are specified by six independent coordinates in three dimensions, irrespective of its shape. Second, the force and moment at a contact are explicitly related to the contact geometry, relative motion and, where necessary, previous history of the pair~\cite{Zhu2007}. Third, for given particle motions the contacts on the same particle are assumed not to interact directly through its deformation, so that the contributions from the individual contacts can be evaluated independently. Explicit integration of the equations of motion is a further numerical choice. An indication of the scale attainable is provided by the sandbox calculations of Nishiura et al.~\cite{Nishiura2019}, involving up to 1.9 billion particles.

One aspect of the above idealisation deserves closer examination. In a rigid grain the distance between any two material points remains unchanged however large the forces acting on the grain. The extent to which this restriction affects the prediction required of a DEM calculation is considered next.

\subsection{Situations in which particle deformation becomes important}
\label{sec:prediction}

The information on particle deformation required in DEM differs widely between applications. Four examples illustrate a progression in what has to be known: the motion of the grains, the stiffness of their contacts, irreversible changes of shape and the distribution of the displaced material.

In the storage and handling of bulk solids in agriculture, food processing, mining and the chemical industries, the change in shape of individual grains is often of secondary importance. In the discharge of hard frictional grains from a silo through a sufficiently large opening (Fig.~\ref{fig:granular}a), the mass discharged per unit time is practically independent of the filling height over a considerable part of the discharge. The grains may move through distances many times their diameters and repeatedly change their neighbours, yet the actual change in shape of each grain is generally unimportant in estimating the discharge rate. For soft particles of low friction, however, Pong\'o et al.~\cite{Pongo2021} found an appreciable reduction in the rate as the filling height decreased. Both friction and deformability were found to be important in accounting for the difference. The handling of soft particles is also of practical importance in the manufacture of consumer products, for example polymer beads formed by solidifying molten drops.

\input{figures/fig01_granular}

In geophysics, geotechnical engineering and non-destructive testing, where wave velocities are employed to characterise granular media, a very small deformation of a grain can be important even when the overall deformation of the assembly is also very small. Suppose that a small disturbance travels through a confined packing of glass beads (Fig.~\ref{fig:granular}b). Practically the same neighbours may remain in contact throughout. The wave velocity nevertheless depends on the confining pressure~\cite{Makse2004}, partly through the incremental stiffness of the contacts.

In powder metallurgy, the manufacture of pharmaceutical tablets and ceramics processing, the deformation of the particles takes over from rearrangement as densification proceeds. In the compaction of a powder in a die both the relative positions and the shapes of the particles may change appreciably~\cite{Fleck1995,Martin2003}. Initially a considerable reduction in volume can be achieved by rearrangement. As the freedom of a grain to move relative to its neighbours is progressively reduced, further densification depends increasingly on its ability to deform. Several flat faces can be identified on the sections through the pressed copper spheres in Fig.~\ref{fig:granular}c. The initially circular elastic particles in Fig.~\ref{fig:granular}d become almost polygonal at an area fraction of 0.97. In the latter case the individual particles can recover their original shapes on complete removal of the loads.

In the manufacture of electrodes for lithium-ion batteries, the destination of the material displaced from the neighbourhood of a contact can be as important as the reduction in volume itself. For incompressible grains the entire reduction in the bulk volume is attributable to the reduction in void space, even when it is achieved almost exclusively by changing the shapes of the grains. The distribution of the displaced material is of considerable practical importance in the calendering of electrodes~\cite{Yi2006,SangrosGimenez2019,Lippke2025}, a step in the production of batteries for electric vehicles and stationary energy storage.

In calendering, a dried coating on a current collector is compressed between rolls. Given the masses per unit area and the true densities of the constituents, the thickness of the coating after recovery gives its average porosity. How the pores are interconnected and the extent of contact between the conducting constituents can hardly be deduced from the thickness alone~\cite{Hille2022,Manju2025}.

The examples progress from the forces transmitted at existing contacts to the destination of the material displaced from them. The latter cannot be obtained from the approach of two particles alone.

\subsection{Modelling deformation with rigid particles}
\label{sec:rigid}

The assumption of rigid particles in DEM does not imply that particle deformation is ignored. In the normal compression of two spheres of radii $R_1$ and $R_2$ along their line of centres, for instance, the effect of their deformation on the normal force may be represented by relating this force to the mutual approach of their centres. If the distance between the centres is $d$, the mutual approach following initial contact is
\begin{equation}
 \delta=R_1+R_2-d.
 \label{eq:approach}
\end{equation}
This quantity can be measured without determining the displacement of any point on either contact surface. If the two spheres are drawn with their original radii at their current positions, their geometrical overlap gives precisely the same approach. The overlap is therefore an exact measure of the mutual approach in this example. How the two contact surfaces deform cannot be inferred from this one measurement.

For a small frictionless contact between two homogeneous isotropic elastic spheres, the Hertz solution~\cite{Hertz1882,Johnson1985} gives
\begin{equation}
 F=\frac{4}{3}E^*\sqrt{R^*}\,\delta^{3/2},\qquad
 \frac{1}{R^*}=\frac{1}{R_1}+\frac{1}{R_2},\qquad
 \frac{1}{E^*}=\frac{1-\nu_1^2}{E_1}+\frac{1-\nu_2^2}{E_2},
 \label{eq:hertz}
\end{equation}
where $F$ is the compressive force and $E_i$ and $\nu_i$ are Young's modulus and Poisson's ratio of sphere $i$, respectively. For a small disturbance about an initially compressed state with $\delta=\delta_0$, the incremental normal stiffness is $2E^*\sqrt{R^*\delta_0}$. Thus the dependence of the contact stiffness on the initial load, referred to in Section~\ref{sec:prediction}, is already accounted for when Eq.~\eqref{eq:hertz} is employed in DEM.

If plastic deformation has occurred during loading, a different force--displacement relationship can be specified for unloading, depending, for instance, on the maximum approach attained. If the force vanishes at a positive approach $\delta_p$, the distance between the centres of the unloaded spheres is then $R_1+R_2-\delta_p$. In this manner, a permanent indentation is represented by a residual overlap of two geometrically unaltered spheres.

There is a subtle difference between the two descriptions. A permanent indentation belongs physically to the surfaces of the two particles. In a contact model the corresponding information is often associated with the \emph{pair} of particles. If one of the particles is rotated and brought into contact with a third particle at the previously indented position, the part of the original indentation to be taken into account remains undetermined. The knowledge of $\delta_p$ for the original pair alone is insufficient for this purpose.

A permanent reduction in the height of a powder compact can consequently be obtained in at least two ways. The grains may occupy different relative positions after unloading. In addition, the centre distance at which the force vanishes may have been reduced by the previous loading. Both effects can be accommodated in conventional DEM. For a charge of mass $M$ in a die of cross-sectional area $A$, the punch force $F_p$ and the height $H$ give the pressure $F_p/A$ and bulk density $M/(AH)$. Neither calculation requires the current shape of an individual grain.

\subsection{Representation by an independent contact law}
\label{sec:limitations}

Suppose that the normal force at contact $i$ is given by
\begin{equation}
 F_i=f_i(\delta_i,\dot{\delta}_i,\vect h_i),
 \label{eq:independent}
\end{equation}
where $\vect h_i$ contains the history variables of the contact. The law is termed independent if these variables are also updated exclusively from the relative motion and loading at this contact. This definition applies equally to a force law deduced from numerical or experimental data if the same restriction is imposed on its arguments.

An independent law cannot respond to loads applied elsewhere on the same particle. Let a particle be compressed between two parallel platens whose separation is then held fixed, and let a further pair of equal and opposite compressive forces be applied in a transverse direction, the symmetry being preserved. For a rigid particle the centre and orientation can remain unchanged. All the arguments of $f_i$ at the original platen contact can therefore be kept identical in the two tests. If a change in the platen reaction is measured, no alteration of the function $f_i$ with the same arguments can reproduce both observations.

A second difficulty concerns the formation of a new contact. Under the original loading a part of the surface initially clear of a lateral wall may come into contact with it. The force at the platens could have been reproduced for the entire loading path without providing any information on the displacement of this part of the surface. Even if the lateral force could be calculated once contact was established, the closure at which it should be introduced would remain unknown.

The geometrical description of a contact between two grains has to be distinguished from the assumption that their interaction can be determined independently of the other contacts. The former can be retained when the latter is relaxed. The central question of the review is therefore \emph{how much information on the deformation of each particle is required for a specified prediction, and how this information can be obtained whilst retaining the computational advantages of DEM.}

\subsection{Scope of the present review}
\label{sec:scope}

The present review is concerned with the deformation of individual particles rather than with the shape representation and contact modelling of rigid particles. The role of particle shape in granular modelling has been reviewed by Zhao et al.~\cite{Zhao2023Shape}. In an earlier review by the author~\cite{FengReview}, the geometrical aspects of contact modelling of non-spherical particles were considered, together with the requirement of energy conservation in the formulation of the elastic contact forces and moments~\cite{FengECC}. An irregular grain may be represented geometrically to a high degree of accuracy and still be assumed rigid. In contrast, even for an initially spherical grain, the determination of its shape under several simultaneous loads is a problem of some complexity. The mechanics of highly deformable grains has been discussed by Bar\'es et al.~\cite{Bares2022Soft}. The wave propagation example indicates why the other extreme is also of interest here.

Two principal lines of development are considered. In the first, the effect of the other loads on a grain is incorporated in the interaction law. In the second, additional degrees of freedom are introduced to describe the deformation. An assembly of bonded spheres, for example, may represent a single deformable grain although each constituent is rigid. A rigid clump of the same spheres possesses no such freedom.

Four aspects are examined for both approaches: the force at an existing contact, its dependence on the other loads, the displacement of an unloaded part of the surface and, where relevant, the internal motion and material history. The information required in each case differs. In particular a quasistatic test of the surface displacement gives little indication of the accuracy attainable in an impact calculation.

The starting material comprised the papers collected for the earlier review and the literature on deformable grains and powder compaction. Further searches by subject, method and article title were made up to December 2026. Preference was given to original developments and investigations in which the deformation of individual grains or a consequence of it could be assessed independently. The selection consequently favours applications for which such observations are available. No systematic screening of all applications has been attempted.

Attention is confined mainly to grains which retain their identity. The constitutive modelling of a compact as a whole~\cite{Cocks2001Compaction}, fragmentation and transport within the pore space are outside the present scope. A related development by the author, the enriched spectral discrete element method~\cite{Feng2026GCM}, is referred to in Section~\ref{sec:challenges}.

The remainder of the paper is organised as follows. The mechanical foundations are set out in Section~\ref{sec:foundations}, where the relationship between the two approaches is examined and the classification adopted is introduced. Continuum descriptions of individual grains are considered in Section~\ref{sec:continuum}. They provide both alternative solutions and a means of assessing the interaction laws of Section~\ref{sec:laws} and the internal degrees of freedom of Section~\ref{sec:internal}. A comparative assessment of the approaches is made in Section~\ref{sec:comparison}. Their principal advantages and limitations are summarised at the beginning of Section~\ref{sec:challenges}, where the outstanding problems which follow from them are discussed. Concluding remarks are given in Section~\ref{sec:conclusions}.

\section{Mechanical foundations and classification}
\label{sec:foundations}

\subsection{Motion and deformation of a particle}
\label{sec:kinematics}

A particle occupying a region $V_0$ in its undeformed configuration is considered. Let $\vect X$ denote the position of a material point relative to the initial centre of mass. With the introduction of a local Cartesian coordinate system translating and rotating with the particle, the current position $\vect x$ of the point can be expressed as
\begin{equation}
 \vect x(\vect X,t)=\vect c(t)+\vect R(t)
             [\vect X+\vect u(\vect X,t)],
 \label{eq:position}
\end{equation}
where $\vect R$ is the proper orthogonal rotation of the frame and $\vect u$ the displacement relative to it. This decomposition underlies the floating frame of reference formulation of flexible multibody dynamics~\cite{Shabana1997,Shabana2020_MultibodySystems}. Even for a large rotation, $\vect u$ may be small.

A convention for determining the frame is required, since a rigid displacement could also be included in $\vect u$. One choice is
\begin{equation}
 \int_{V_0}\rho_0\vect u\dd V_0=\vect 0,\qquad
 \int_{V_0}\rho_0\vect X\times\vect u\dd V_0=\vect 0,
 \label{eq:frame}
\end{equation}
where $\rho_0$ is the initial density. Conditions of this kind define a floating reference frame~\cite{Canavin1977}. The first condition identifies $\vect c$ with the current centre of mass. The second gives mass orthogonality to infinitesimal rigid rotations. Its time derivative, with fixed reference coordinates, is the linearised condition that the relative angular momentum vanish, the term in $\vect u\times\dot{\vect u}$ being omitted. It does not eliminate the angular momentum of deformation, since the current moment arm is $\vect X+\vect u$.

\subsection{Representation of the deformation}
\label{sec:representation}

For many of the formulations to be discussed, a common representation of the relative displacement is
\begin{equation}
 \vect u(\vect X,t)=\sum_{\alpha=1}^{m}q_\alpha(t)
                         \boldsymbol\Phi_\alpha(\vect X)
                 =\boldsymbol\Phi(\vect X)\vect q(t).
 \label{eq:expansion}
\end{equation}
The functions $\boldsymbol\Phi_\alpha$ determine which deformations can be represented and the amplitudes $q_\alpha$ determine their extent. The functions may describe uniform strains, vibration modes or displacements interpolated from a mesh. If each satisfies Eq.~\eqref{eq:frame}, so does their linear combination. In a bonded network the same representation may be applied at the constituent centres.

\subsection{Work of the contact forces}

\label{sec:work}

For forces $\vect f_i$ acting at material points $\vect X_i$, a virtual change of $q_\alpha$ at fixed rigid pose gives the generalised force
\begin{equation}
 Q_\alpha=\sum_i \boldsymbol\Phi_\alpha(\vect X_i)\mathbin{\cdot}
                          (\vect R\trans\vect f_i).
 \label{eq:generalised}
\end{equation}
For a distributed load the corresponding traction is integrated over the current patch. The radial expansion of a sphere pressed against a rough platen provides an example. The tangential tractions opposing this expansion have a zero resultant by symmetry, although their work in a virtual radial expansion need not vanish. A force resultant alone would lose this contribution.

Similarly, a mode excited by forces at the poles may vanish at the equator. Its contribution to the axial approach is then of no direct assistance in determining the lateral expansion.

\subsection{Relationship between the two extensions of DEM}
\label{sec:condensation}

Elimination of the internal variables of an elastic grain in equilibrium yields an interaction law coupling its contacts. An elastic grain is considered in quasistatic equilibrium with energy $\Pi(\boldsymbol\delta,\vect q)$ for prescribed closures $\boldsymbol\delta$ and fixed rigid pose. Restraints balance any resultant force and moment. The choice of frame in Eq.~\eqref{eq:frame} supplies no such restraints.

For an equilibrium configuration $\vect q_*$, $\Pi_q=\vect 0$ and the work-conjugate compressive reactions are $\vect F=\Pi_\delta$, where subscripts denote partial differentiation. On a smooth equilibrium branch with an unchanged active contact set and a non-singular internal tangent, differentiation of the equilibrium equations yields
\begin{equation}
 \frac{\partial\vect q_*}{\partial\boldsymbol\delta}
       =-\Pi_{qq}^{-1}\Pi_{q\delta},\qquad
 \vect K_c=\frac{\partial\vect F}{\partial\boldsymbol\delta}
       =\Pi_{\delta\delta}-\Pi_{\delta q}\Pi_{qq}^{-1}\Pi_{q\delta}.
 \label{eq:schur}
\end{equation}
All the derivatives on the right hand side are evaluated at equilibrium. This is the familiar static condensation procedure~\cite{Guyan1965}. Of particular interest here is that even if $\Pi_{\delta\delta}$ is diagonal, $\vect K_c$ is generally fully populated.

As a simple illustration, let $q$ represent the axial shortening of a particle and $\beta q$ the associated increase in its lateral dimension. Two opposing pairs of contacts are assumed to be already active. For small increments about this state a possible quadratic energy is
\begin{equation}
 \Pi=\tfrac12 k q^2+\tfrac12 k_z(\delta_z-q)^2
                  +\tfrac12 k_x(\delta_x+\beta q)^2,
 \label{eq:one-mode}
\end{equation}
where $k$ is the stiffness of the deformation mode and $k_z$ and $k_x$ are the effective stiffnesses of the axial and lateral pairs, respectively. The opposite signs of $q$ in the two contact terms follow directly from the assumed deformation. Elimination of $q$ gives
\begin{equation}
 q_*=\frac{k_z\delta_z-\beta k_x\delta_x}{k+k_z+\beta^2 k_x},
 \qquad
 \frac{\partial F_z}{\partial\delta_x}
 =\frac{\partial F_x}{\partial\delta_z}
 =\frac{\beta k_x k_z}{k+k_z+\beta^2 k_x}.
 \label{eq:one-cross}
\end{equation}
For positive stiffnesses and $\beta>0$ an increase of lateral closure increases the axial reaction at fixed height. Elimination gives exactly the same incremental reactions as the assumed one-mode model.

For a free particle the increments must be self-equilibrated or the rigid motion must also be determined. Equation~\eqref{eq:schur} applies to the current contact set. Detecting another contact requires retention or recovery of the displacement at a previously unloaded point. In dynamics, elimination generally introduces a dependence on the previous loading.

\subsection{Compression of a sphere with lateral clearance}
\label{sec:clearance}

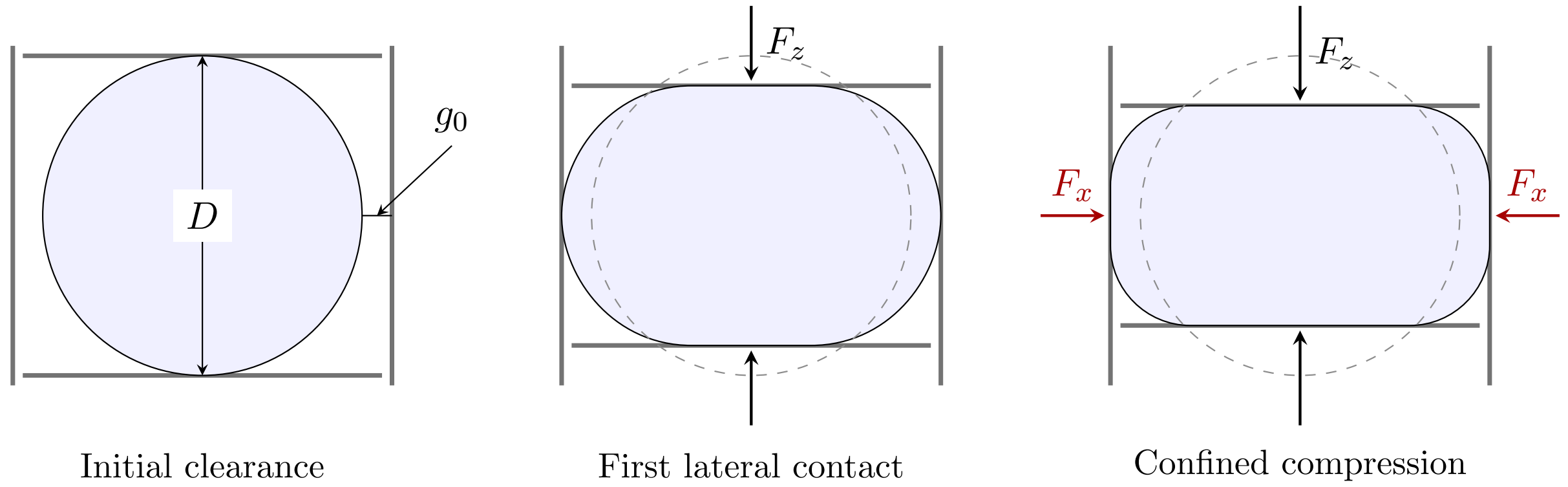
\begin{figure}[tbp]
\centering
\resizebox{.98\linewidth}{!}{%
\begin{tikzpicture}[x=1mm,y=1mm,>=stealth]
\foreach \x/\h/\t in {0/16/Initial clearance,55/13/First lateral contact,110/11/Confined compression}{
\begin{scope}[shift={(\x,0)}]
\draw[black!55,line width=1.3pt] (-19,-17)--(-19,17) (19,-17)--(19,17)
 (-18,\h)--(18,\h) (-18,-\h)--(18,-\h);
\ifnum\h=16
\draw[fill=blue!6!white] (0,0) circle (16);
\draw[<->] (0,-16)--(0,16) node[midway,fill=white] {$D$};
\draw[<-] (17.5,0)--(25,7) node[above] {$g_0$};
\draw[thin] (16,0)--(19,0);
\else
\ifnum\h=13
\draw[fill=blue!6!white] (-6,13)--(6,13) .. controls (14,13) and (19,6) .. (19,0)
 .. controls (19,-6) and (14,-13) .. (6,-13)--(-6,-13)
 .. controls (-14,-13) and (-19,-6) .. (-19,0) .. controls (-19,6) and (-14,13) .. cycle;
\else
\draw[rounded corners=8mm,fill=blue!6!white] (-19,-11) rectangle (19,11);
\foreach \s in {-1,1}{\draw[->,thick,red!65!black] (26*\s,0)--(19.6*\s,0) node[midway,above] {$F_x$};}
\fi
\draw[dashed,black!45] (0,0) circle (16);
\draw[->,thick] (0,21)--(0,\h+.5) node[midway,right] {$F_z$};
\draw[->,thick] (0,-21)--(0,-\h-.5);
\fi
\node at (0,-25) {\small \t};
\end{scope}}
\end{tikzpicture}}
\caption{Symmetric compression of a sphere between platens with a lateral clearance $g_0$ on each side. The dashed circles indicate the original sphere. The deformed profiles are schematic. At first touch the lateral reaction is zero.}
\label{fig:clearance}
\end{figure}

A sphere of diameter $D=2R$ is compressed symmetrically by rigid platens whose separation is reduced by $\Delta$ (Fig.~\ref{fig:clearance}). Two rigid lateral walls are initially at a distance $g_0>0$ from the sphere. All contacts are frictionless.

For the unconfined sphere Tatara and co-workers~\cite{Tatara1991_RubberSphere,Tatara1991_Part2} investigated the axial reaction $F_z$ and lateral expansion $u_r$ on one side. With the walls present the closure at first touch is the smallest positive root of
\begin{equation}
 g(\Delta_*)=g_0-u_r(\Delta_*)=0.
 \label{eq:gap}
\end{equation}
One free expansion curve thus suffices for several clearances. Subsequent confinement alters $F_z$ and produces a lateral reaction $F_x$. If the walls move symmetrically inwards through a total reduction $\dd\delta_x$ in separation, the work of the pair is $F_x\dd\delta_x$, where $F_x$ is the reaction on one wall.

The axial force, free expansion, first touch and subsequent reactions can be examined separately. Even when a free displacement can be calculated at a given point, it may have been omitted from the search for new contacts. The test gives no direct information on internal vibration.

\subsection{Classification adopted in the present review}
\label{sec:classes}

\begin{figure}[tbp]\centering
\resizebox{\linewidth}{!}{%
\begin{tikzpicture}[x=1mm,y=1mm,every node/.style={font=\small,align=center},
 box/.style={draw=black!65,fill=blue!4,minimum height=11mm,inner sep=2pt}]
\node[box,text width=88mm] (d) at (80,25) {Extensions of conventional DEM};
\node[box,text width=39mm] (a) at (0,0) {\textbf{A}\quad Continuum\\Volume or boundary};
\node[box,text width=42mm] (b) at (52,0) {\textbf{B}\quad Interaction laws\\Coupled contacts};
\node[box,text width=43mm] (c) at (107,0) {\textbf{C}\quad Particle kinematics\\Internal variables};
\draw[->] (52,19.5)--(b.north);
\draw[->] (107,19.5)--(c.north);
\node at (0,12) {Continuum reference};
\draw[->] (0,9)--(a.north);
\draw[->,blue!50!black,thick,dashed] (a.east)--(b.west);
\draw[->,blue!50!black,thick,dashed] (c.west)--(b.east);
\node[font=\footnotesize,text=blue!50!black] at (52,-10) {Static elimination of internal variables};
\draw[blue!50!black,thin] (25,-1)--(25,-7)--(29,-9) (79,-1)--(79,-7)--(75,-9);
\draw (107,-5.5)--(107,-16) (-4,-16)--(115,-16);
\foreach \x/\k/\t in {-4/C1/Homogeneous strain,35/C2/Generalised modes,75/C3/Bonded networks,115/C4/Shape energies}{
\node[box,text width=36mm] at (\x,-25) {\textbf{\k}\\\t};
\draw[->] (\x,-16)--(\x,-19.5);}
\end{tikzpicture}}
\caption{Principal representations of particle deformation. A provides the continuum reference for B and C. The broken arrows indicate how a law of class B can be obtained by eliminating internal variables from a formulation of class A or C, subject to the conditions in Section~\ref{sec:condensation}.}
\label{fig:classes}
\end{figure}
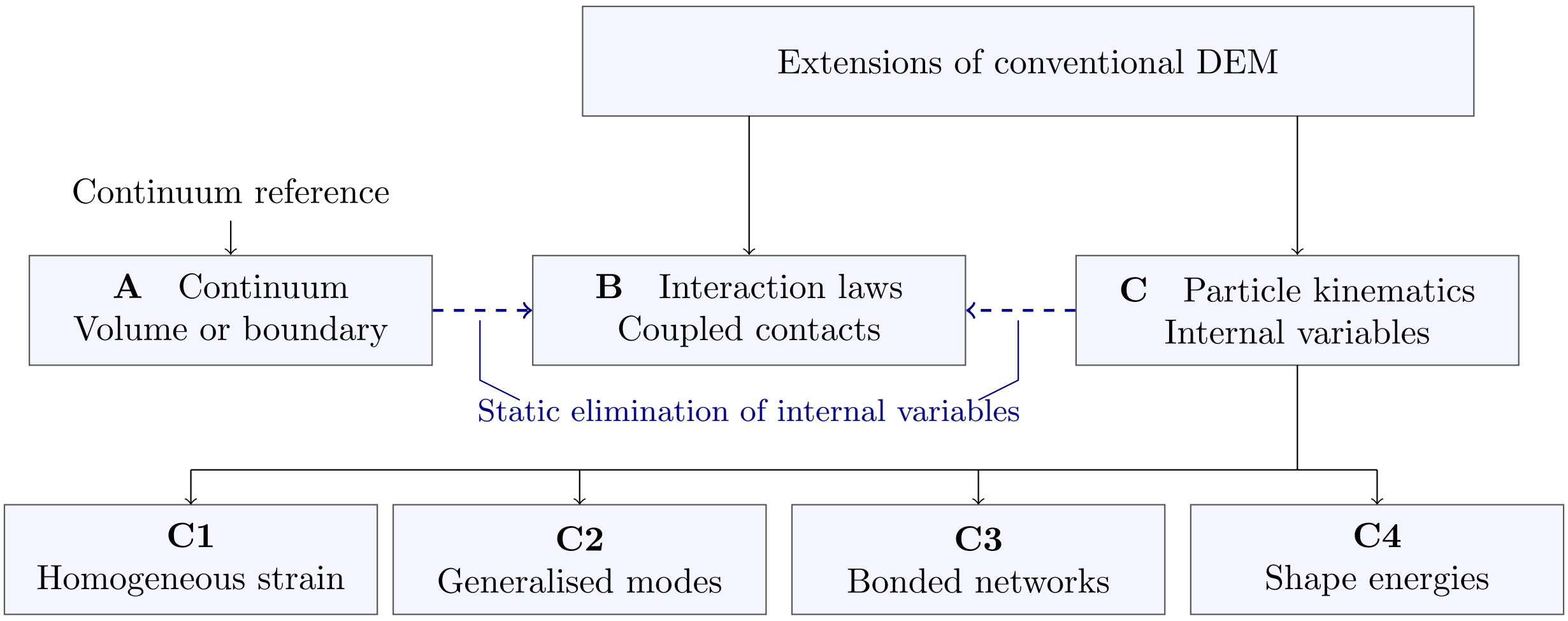

The methods reviewed in this paper are classified according to how the deformation of an individual grain is represented (Fig.~\ref{fig:classes}). Continuum descriptions (A), interaction laws (B) and the four forms of additional kinematic freedom (C1--C4) are considered in Sections~\ref{sec:continuum}, \ref{sec:laws} and~\ref{sec:internal}, respectively.

The continuum description (A) serves as a reference. In B the effects of deformation are introduced through the interactions, whereas in C the particle is given additional kinematic freedom, whether determined dynamically or quasistatically. A homogeneous strain (C1) is itself a modal approximation (C2). It is distinguished here because the overall geometry follows directly from the strain. A triangulated surface may bound a continuum mesh, be attached to a bonded network (C3) or possess its own shape energy (C4). It is the mechanical use made of the surface which distinguishes these descriptions.

\section{Continuum-based descriptions of deformable particles}
\label{sec:continuum}

Continuum descriptions resolve the deformation of each grain to the accuracy permitted by the discretisation and the assumed material model, and form class A in Fig.~\ref{fig:classes}. They are considered here both as methods in their own right and as a source of reference solutions for assessing the approximations of Sections~\ref{sec:laws} and~\ref{sec:internal}. Their cost for large assemblies, discussed at the end of the section, motivates the reductions considered subsequently.

In constitutive descriptions of powder compaction~\cite{Fleck1995,Storakers1999} the compact is treated as a continuum. Here, in contrast, each grain is treated as a continuum, part of whose boundary conditions are supplied by its neighbours.

For two non-adhesive particles, let $g_n$ denote the current normal gap and $p_n$ the contact pressure taken positive in compression. In addition to the governing equations for the individual particles, the unilateral conditions
\begin{equation}
 g_n\geq 0,\qquad p_n\geq 0,\qquad p_n g_n=0
 \label{eq:unilateral}
\end{equation}
apply locally, together with the appropriate tangential conditions~\cite{Laursen2002,Wriggers2006}. Both the contact area and the pressure distribution are generally unknown. Integrating the traction gives the force required in DEM.

\subsection{Multi-particle finite element methods}
\label{sec:fem}

In the multi-particle finite element method (MPFEM) the meshes of two grains are generally non-matching. The gap may be evaluated by node projection or in a weighted integral over interacting surface segments as in mortar methods~\cite{PusoLaursen2004}. Enforcement by penalty or multipliers is a separate choice.

Procopio and Zavaliangos~\cite{Procopio2005_MultiAxialCompaction} identified local plastic strains along heavily loaded chains at relatively low overall densities. Rearrangement and plastic flow can thus occur simultaneously. Other applications include aluminium powders~\cite{Lee2009} and cohesive grains~\cite{Ku2023_DeformableCohesiveMPFEM}. Solutions for a few confined particles can also supply corrections to a pair law~\cite{Harthong2009_HighDensityCompaction}. Transfer from isotropic to die compression at the same density requires separate assessment.

In non-smooth contact dynamics the normal velocity at closed contacts enters the time discretisation. The condition of non-penetration alone cannot determine the normal velocity of separation after impact. A further relation specifying restitution is required. Coupling with finite elements permits the reactions to be determined together with the deformable body motion~\cite{Cantor2020_DeformableCompaction,CardenasBarrantes2022_SoftGranular3D}. For rubberlike cylinders Vu et al.~\cite{Vu2019_RubberlikeCompaction} compared local deformation from a neo-Hookean calculation with image correlation measurements, in addition to the overall force.

\subsection{Combined finite--discrete element methods}
\label{sec:fdem}

In combined finite--discrete element methods (FDEM) fracture exposes new surfaces which can subsequently make contact~\cite{Munjiza1995_CombinedFinite,Munjiza2004,Lisjak2014}. For intact grains the distinction from MPFEM largely concerns the elements, contact treatment and solution procedure. Examples include two-dimensional compaction of irregular grains~\cite{Gethin2006_CombinedDiscreteFinite} and three-dimensional compression using a two-stage search and stabilised elements~\cite{Frenning2008_FiniteDiscreteCompaction,Frenning2010_GranuleBedCompression}.

For a penalty pressure $p_n=k_p\langle-g_n\rangle_+$, the force stiffness over a uniformly loaded area $A$ is $k_p A$. On refinement the area associated with a surface node is reduced and, for a given $k_p$, so is the corresponding nodal stiffness. Keeping the latter fixed would increase the pressure required to produce the same penetration. When deformation is fully resolved by the elements, penetration is a numerical error. With a compliant interface and a coarse mesh the contributions of both to the indentation have to be established.

\subsection{Virtual element methods}
\label{sec:vem}

In the virtual element method~\cite{BeiraoDaVeiga2013}, projection onto a polynomial space gives the consistent stiffness without explicit interior shape functions. Polygonal and polyhedral boundaries facilitate contact discretisation~\cite{Wriggers2016_VEMContact}. Gay Neto et al.~\cite{Gay2021} used one element per polyhedral grain and examined stiffness and mass stabilisation. With $n_v$ vertices there may still be $3n_v$ displacement components.

Even when uniform strain is reproduced exactly, the displacement under a vertex load may depend on the stabilisation. Subdivision of the interior at fixed boundary resolution would distinguish this effect from that of refining the contact surface.

\subsection{Material point and meshfree methods}
\label{sec:mpm}

Large distortion may necessitate remeshing and the transfer of material history. In the material point method (MPM)~\cite{Sulsky1994} the history travels with material points and the equations of motion are solved on a background grid. A single velocity at a node shared by two grains can prevent separation or slip. This difficulty is addressed by separate velocity fields with contact conditions~\cite{Bardenhagen2000}. Generalised interpolation~\cite{Bardenhagen2004} reduces the stress oscillations which may occur as the material points cross the boundaries of the grid cells.

Nezamabadi et al.~\cite{Nezamabadi2015,Nezamabadi2017_SoftGranular} coupled implicit MPM with contact dynamics (Fig.~\ref{fig:granular}d). Even without material remeshing, the narrow gaps between adjacent free surfaces must be resolved to predict first contact.

Mollon~\cite{Mollon2016_MultibodyMeshfree,Mollon2018_CompliantGranular} employed field nodes within each grain. Castro and Radl~\cite{Castro2024} coupled smoothed particle hydrodynamics (SPH)~\cite{Gray2001} with DEM. In both cases the neighbours supporting a material approximation must be distinguished from neighbouring grains in contact. PeriDEM~\cite{Jha2025} provides a related example in which the internal response is determined by peridynamics.

\subsection{Boundary element methods and boundary reduction}
\label{sec:bem}

For a homogeneous linearly elastic grain without body forces, the boundary displacements and tractions are related through the elastic fundamental solutions. A boundary element discretisation~\cite{Brebbia1984,Bonnet1999,Hsiao2008_BoundaryIntegralEquations} gives
\begin{equation}
 \vect H\vect u_b=\vect G\vect t_b,
 \label{eq:bem}
\end{equation}
where $\vect u_b$ and $\vect t_b$ are boundary displacement and traction parameters. The matrices include integrals of the fundamental solutions, with the free term in $\vect H$. Singular integration is required on the element containing the source point. The displacement-to-traction map is the Poincar\'e--Steklov operator. Its inverse for a free grain requires equilibrated loading and specification of the rigid motion.

A corresponding discrete boundary stiffness can be obtained by eliminating the interior displacements of a finite element mesh. With the internal and boundary variables denoted by subscripts $a$ and $b$, respectively, the reduction gives
\begin{equation}
 \vect f_b=\left(\vect K_{bb}-\vect K_{ba}\vect K_{aa}^{-1}
           \vect K_{ab}\right)\vect u_b .
 \label{eq:boundary}
\end{equation}
Here $\vect K_{aa}$ is non-singular and the interior is unloaded. The components of $\vect f_b$ are work-equivalent nodal forces, distinct from point tractions. For harmonic motion the elimination involves $\vect K-\omega^2\vect M$. A static reduction cannot in general represent the frequency dependence.

The distinction between the two operators is important when a DEM force is to be applied to a discretised surface. In the finite element description, a pressure prescribed over part of a face gives nodal forces by integration against the displacement shape functions. Application of the resultant at the nearest node may give the correct total force and an incorrect moment. It can also alter the measured displacement at the point of loading as the surface is refined.

Let $C$ and $U$ denote the loaded and unloaded parts of the boundary, respectively. On restricting the rigid motion, the displacements can be expressed in terms of the corresponding blocks of the flexibility matrix $\vect S$ as
\begin{equation}
 \vect u_C=\vect S_{CC}\vect f_C,\qquad
 \vect u_U=\vect S_{UC}\vect f_C,
 \label{eq:freeboundary}
\end{equation}
since $\vect f_U=\vect 0$. The first relation determines the platen approach. The second is required for evaluating the lateral clearance. It need not be formed for the whole of $U$ if the prospective contact points are known.

Which rows of the operator are required may change as the grain moves. For a grain rotating between two platens, for instance, rows of the operator previously employed only for recovery may be required in solving for the forces. The saving obtained by retaining a fixed small set of surface points depends on the extent to which such changes can be anticipated. Retaining only $\vect S_{CC}$ discards that information.

Spherical geometry permits analytical or spectral simplifications~\cite{TitovichNorris2012,Sadraie2007}. Finite deformation and material nonlinearity can reintroduce domain integrals~\cite{Polizzotto2000,Telles1999}.

\subsection{Computational considerations for particle assemblies}
\label{sec:continuumcost}

Some numerical checks on the calculated deformation of an individual grain are indicated in Table~\ref{tab:continua}. The number of unknowns per grain alone can be a misleading measure of efficiency. The matrix in Eq.~\eqref{eq:boundary} is generally dense even if the original stiffness is sparse. On the other hand, for a large assembly of identical elastic grains it may be necessary to construct this matrix only once in a local coordinate system.

\begin{table}[tbp]\reviewtable
\caption{Numerical checks for the deformation of an individual grain. For a penalty formulation the sensitivity to the penalty stiffness should also be examined at each resolution.}
\label{tab:continua}
\begin{tabularx}{\linewidth}{@{}LLL@{}}
\toprule
Method & Resolution or contact treatment & Quantities to compare \\
\midrule
Finite elements & Refine the surface on the scale of the contact radius & Penetration, reaction and lateral expansion. Check for locking near incompressibility \\
Combined finite--discrete elements & Search the existing and newly exposed faces & Check contact work on subdivision of a face and the energy dissipated on separation \\
Virtual elements & Vary the stabilisation at fixed boundary resolution, then refine & Change in displacement and contact work for the same loading \\
Material points & Separate the velocity fields of grains sharing a grid cell & Translate the initial grid and compare contact impulses on refinement \\
Meshfree and SPH & Update the neighbourhood of surface points & Check force balance and the effect of incomplete support near a free surface \\
Boundary elements or condensed finite elements & Refine the loaded region and the remaining surface separately & Reaction at the load and displacement at a prospective contact \\
\bottomrule
\end{tabularx}
\end{table}

The principal advantage of a continuum description is that the contact area, the pressure and the displacement of the free surface are resolved to the accuracy of the discretisation, for general material laws. Its principal limitation is the cost of resolving moving contact patches on every grain, together with the sensitivity to mesh, penalty or stabilisation parameters indicated in Table~\ref{tab:continua}.

Almost any part of a rotating grain may become loaded. The cost of resolving a small moving patch on every grain, whilst retaining sufficient accuracy elsewhere for the contact search, motivates a reduction to quantities evaluated at contacts.

\section{Accounting for particle deformation through interaction laws}
\label{sec:laws}

Interaction-law approaches (class B) introduce no independent deformation coordinates. The extent to which the calculation can thereby be simplified is examined in this section, beginning with a single contact.

\subsection{Local contact models}
\label{sec:local}

The accuracy of the Hertz solution for an isolated pair~\cite{Johnson1985,Dintwa2008_AccuracyHertz,Barber2018_ContactMechanics} and that of its application to a grain under several loads are separate matters. In the latter the effect of the other loads on the local approach is usually neglected.

Even for the isolated pair, the stiffness to be assigned to an equivalent linear spring is not unique. To reproduce the force $F_0$ at $\delta_0$ the stiffness is $F_0/\delta_0$. For small oscillations about the same state it is $3F_0/(2\delta_0)$. Equating the work up to $\delta_0$ gives a third value, $4F_0/(5\delta_0)$.

The tangential response of an elastic contact depends on the history of the loading. Suppose now that a small tangential force is applied to the two spheres whilst the normal force $F_n$ is maintained. With $a=\sqrt{R^*\delta}$, the incremental normal stiffness $k_n$ and the initial tangential stiffness $k_t$ for sticking are given by~\cite{Johnson1985,Barber2018_ContactMechanics}
\[
 k_n=2E^*a,\qquad k_t=8G^*a,\qquad
 \frac{1}{G^*}=\frac{2-\nu_1}{G_1}+\frac{2-\nu_2}{G_2},
\]
where $G_i$ is the shear modulus. Both stiffnesses vary as $F_n^{1/3}$. For identical materials $k_t/k_n=2(1-\nu)/(2-\nu)$. On increasing the tangential force at constant $F_n$, slip spreads from the edge and the incremental stiffness decreases. The subsequent response depends on the history of both loads~\cite{Mindlin1953}. A spring of the initial stiffness limited by $\mu F_n$ cannot reproduce the growth of the slip region.

A tangential spring must also be referred to the current contact frame. Projection onto the new tangent plane can shorten the spring and the change in normal leaves the spin about it undetermined. A rotation with the normal supplemented by the mean spin of the spheres is one possible choice.

For two spheres spinning relative to one another about the common normal, the tangential tractions can have zero resultant and a finite twisting moment. A single force at the nominal contact point supplies no such couple. Similarly, applying the normal force along the line of centres excludes rolling resistance due to a shift of the centre of pressure. Where tractions are resolved, their moment should be evaluated before introducing additional rotational resistance.

Different loading and unloading stiffnesses~\cite{Walton1986} and rate-dependent forces~\cite{Brilliantov1996} can both give rise to energy dissipation in a normal collision. For a viscoelastic material with a characteristic relaxation time $t_r$, the ratio $t_r/t_l$, or Deborah number, is of interest, where $t_l$ is the duration of loading. This duration may itself vary with the impact velocity.

In plastic indentation~\cite{Thornton1997,VuQuoc1999}, two laws giving the same energy loss can give different residual impressions. For a frictionless circular Hertz contact with $\nu=0.30$ the maximum shear stress is approximately $0.31p_0$, where $p_0$ is the peak pressure~\cite{Johnson1985}. By the Tresca criterion first yield occurs at $p_0/Y\simeq1.6$, with $Y$ the uniaxial yield stress.

For smooth adhesive spheres the work of adhesion per unit area is denoted by $w$ and the range of attraction by $z_0$. Large and small values of the Tabor parameter $[R^*w^2/(E^{*2}z_0^3)]^{1/3}$~\cite{Tabor1977} correspond to the Johnson--Kendall--Roberts and Derjaguin--Muller--Toporov limits~\cite{Johnson1971_SurfaceEnergy,Derjaguin1975,Maugis1992}. The pull-off forces under force control have magnitudes $3\pi wR^*/2$ and $2\pi wR^*$ respectively. Both adhesion and permanent deformation are considered by Luding~\cite{Luding2008} and Gonzalez~\cite{Gonzalez2019}.

All these effects may enter a local law without altering the restriction expressed by Eq.~\eqref{eq:independent}.

\subsection{Contact geometry and interaction potentials}
\label{sec:geometry}

For non-spherical particles the approach in Eq.~\eqref{eq:approach} has no unique generalisation~\cite{FengReview}. If the contact energy $W$ is a differentiable function of the overlap volume $V_o$, the force and moment for a relative translation $\dd\vect s$ and rotation $\dd\boldsymbol\theta$ about a specified point follow from
\begin{equation}
 \vect f\cdot\dd\vect s+\vect m\cdot\dd\boldsymbol\theta
       =-W'(V_o)\dd V_o .
 \label{eq:overlapenergy}
\end{equation}
The geometric variations on the right hand side must refer to the same motion as that on the left. This is one example of the energy-conserving contact (ECC) formulation~\cite{FengECC}. The mechanical consistency of the force and moment for the assumed energy can be established independently of the suitability of that energy for a particular material. A similar distinction applies to accurate shape representations based on spherical harmonics~\cite{WangSH,FengSH2021}.

A zero level set fixed in the particle axes~\cite{Kawamoto2016} may represent a rigid surface of considerable complexity. To predict the closure of the lateral gap, the zero set must change in these axes or an equivalent correction must enter the gap calculation (Section~\ref{sec:modal-ls}).

\subsection{Nonlocal and multiple-contact formulations}
\label{sec:nonlocal}

Let $w_i(F_i)$ be the mutual approach due to the local deformation at contact $i$. In small-strain elasticity the contributions of other loads can be superposed. A representative form of the compatibility equations is
\begin{equation}
 \delta_i=w_i(F_i)+\sum_{j\ne i}S_{ij}F_j,\qquad i=1,\ldots,n,
 \label{eq:influence}
\end{equation}
where $\delta_i$ is the nominal closure from rigid motion. The signed coefficients $S_{ij}$ include projections from both grains onto the normal at $i$. Outward motion towards the opposing surface reduces the closure required for a given force.

For confined elastic spheres Gonzalez and Cuiti\~no~\cite{GonzalezCuitino2012} employed the displacement at one point due to a concentrated force at another. The influence depends on the angle subtended at the centre. After correcting the approaches the Hertz forces are recalculated and the procedure repeated. Changes in contact directions require a corresponding change of the coefficients~\cite{Gonzalez2016_CompressibleGranular}.

A corrected approach need not suffice to determine the contact area. In the Hertz relation $a^2=R^*w$, the curvature as well as the approach may be affected by remote loads. Agarwal and Gonzalez~\cite{AgarwalGonzalez2018} considered corrections to the radius and curvature up to the impingement of neighbouring contacts. Once patches meet, the allocation of a separate area and indentation to each requires further consideration.

Brodu et al.~\cite{Brodu2015,Brodu2015_MicroscopicForceImaging} compared calculated and inferred forces within a compressed packing (Section~\ref{sec:predictive}). In dense simple shear Ghods et al.~\cite{Ghods2022} found appreciable sensitivity of the stress to Poisson's ratio at high particle volume fractions.

Even with fixed $S_{ij}$ the equations are coupled and generally nonlinear. For the iteration obtained by inverting each $w_i$ separately, the linearised iteration matrix is $-\vect D^{-1}\vect S_o$, with $\vect D=\mathrm{diag}(w_i'(F_i))$ positive and $\vect S_o$ the off-diagonal influences. A spectral radius below unity suffices for local convergence about a regular solution with positive forces. Small individual corrections give no such assurance for many neighbours. Using preceding forces without iteration introduces a lag, detectable for instance through the work over a closed elastic cycle on reducing the step.

A correction can also be evaluated at a point where the local force is zero. A search restricted to pairs already overlapping in their original geometries may exclude precisely the pair for which the correction is required. Potential and loaded contacts therefore have to be distinguished.

\subsection{Bulk deformation and high-density compaction}
\label{sec:bulk}

Harthong et al.~\cite{Harthong2009_HighDensityCompaction} employed a local relative density to describe the rapid stiffening at high densities. Related developments were reported by J\'erier et al.~\cite{Jerier2011}. Persson and Frenning~\cite{Persson2015} used the change in Voronoi cell volume in an extended truncated-sphere model.

Another possibility is to determine a stress measure from the forces acting on a particle. Giannis et al.~\cite{Giannis2021_StressMultiContact} introduced the trace of the particle stress tensor into a local force--displacement relationship. The resulting scalar measure can be evaluated by a single summation over the contacts. Two systems of forces having the same stress trace may, however, produce quite different displacements in a particular direction. For instance, rotating the axis of a diametral compressive load on a sphere through a right angle leaves this scalar invariant and interchanges the loaded pole and an unloaded point on the equator.

An alternative means of taking account of the material displaced by indentation is to increase the effective radius of a sphere. In the implementation of Haustein et al.~\cite{Haustein2017} in YADE, the increase is determined from overlap so as to conserve material volume. This modification has an immediate effect on the search for new contacts. It also illustrates the distinction between conserving the total volume and correctly distributing the displaced material over the surface.

Zunker and Kamrin~\cite{Zunker2024Part1,Zunker2024} employed dimensionality reduction~\cite{Popov2015_MDR} for adhesive elastic--plastic contacts and introduced a bulk response as the available free surface is exhausted. Further indentation then increasingly involves material compressibility. This source of stiffness differs from the elastic coupling of well separated patches.

At high compaction two particles with a nominal overlap may be separated by a third particle. Zunker et al.~\cite{Zunker2025} introduced a topological penalty to screen such contacts. Their example and that in Section~\ref{sec:nonlocal} illustrate why simply enlarging the search radius cannot eliminate both spurious and missed contacts.

\subsection{Capabilities of interaction-law approaches}
\label{sec:lawlimits}

\begin{table}[tbp]\reviewtable
\caption{Additional information introduced into representative interaction laws. The last column gives a separate point to be examined for each formulation.}
\label{tab:laws}
\begin{tabularx}{\linewidth}{@{}LLL@{}}
\toprule
Formulation & Information available & Further assessment \\
\midrule
Local loading--unloading law & Indentation and history of a pair & Transfer of a residual impression to a new neighbour \\
Contact potential for a prescribed shape & Variation of the intersection geometry with rigid motion & Movement of the unloaded surface relative to the particle \\
Elastic influence functions & Positions and loads at other contacts & Recomputation of candidate gaps before contact \\
Stress or density correction & Average state of a grain or its neighbourhood & Distinction between two loading directions \\
Effective radius and truncation & Volume displaced or surface left free & Distribution of the lateral expansion \\
Bulk response with contact screening & Confinement and obstruction by other particles & Detection of both missing and spurious force paths \\
\bottomrule
\end{tabularx}
\end{table}

The restriction of an independent pair law does not apply to all the formulations in Table~\ref{tab:laws}. An elastic influence function evaluated over the surface may supply all the displacements required. The difficulty lies in obtaining and updating this information economically for irregular grains, particularly when irreversible deformation has occurred.

The principal advantage of an interaction law is that no independent deformation coordinates are introduced, so that the rigid-body coordinates and explicit integration of DEM can be retained. Its principal limitation is that the displacement of the free surface is available only at points at which the law is evaluated, and an independent law cannot respond to loads applied elsewhere on the same particle.

\section{Discrete particles with internal degrees of freedom}
\label{sec:internal}

\begin{figure}[tbp]
\centering
\resizebox{\linewidth}{!}{%
\begin{tikzpicture}[x=1mm,y=1mm,>=stealth,every node/.style={font=\small,align=center}]
\foreach \x/\yr in {36/1980,61/1990,86/2000,111/2010,136/2020,151/2026}{
\draw[black!20] (\x,-14)--(\x,57);
\node[above] at (\x,57) {\yr};}
\foreach \y/\txt in {50/C1. Homogeneous strain,36/C2. Generalised modes,22/C3. Bonded networks,8/B. Interaction laws,-6/C4. Shape energies}{
\node[anchor=east] at (32,\y) {\txt};
\draw[black!50,->] (33,\y)--(159,\y);}
\foreach \xx/\yy/\u/\v in {131/50/119/54,151/36/135/32,128.5/22/122/18,146/22/137/26,151/22/149/18,108.5/8/92/12,116/8/103/4,123.5/8/123/12,148.5/8/144/4}
{\draw[black!55,thin] (\xx,\yy)--(\u,\v);}
\foreach \x/\y in {48.5/50,131/50,141/50,151/50,53.5/36,113.5/36,151/36,96/22,128.5/22,146/22,151/22,108.5/8,116/8,123.5/8,148.5/8,131/-6,138.5/-6}
{\fill[blue!50!black] (\x,\y) circle (.85mm);}
\draw[black!55,thin] (131,-6)--(122,-2) (138.5,-6)--(144,-10);
\foreach \x/\y/\t in {48.5/54/Shi and Goodman,116/54/Rojek et al.,143/46/Mollon,153/54/Li et al.,53.5/40/Williams and Mustoe,113.5/40/Jin et al.,134/32/Henzel and Karapiperis,96/26/Potyondy and Cundall,122/18/Dosta et al.,136/26/Wang et al.,149/18/Zhang et al.,87/12/Harthong et al.,101/4/Gonzalez and Cuiti\~no,123/12/Brodu et al.,144/4/Zunker et al.,118/-2/Boromand et al.,144/-10/Wang et al.}
{\node[fill=white,inner sep=.45mm] at (\x,\y) {\t};}
\end{tikzpicture}}
\caption{Selected developments in the representation of particle deformation. The classes in Fig.~\ref{fig:classes} may overlap. The dots identify formulations selected from Sections~\ref{sec:laws} and~\ref{sec:internal}, placed at the year of publication or, for Henzel and Karapiperis~\cite{Henzel2026}, of the preprint. The two contributions by Wang et al. concern a bonded skeleton~\cite{Wang2024Skeleton} and a triangulated surface~\cite{Wang2021_DeformableParticles3D}, respectively.}
\label{fig:dates}
\end{figure}
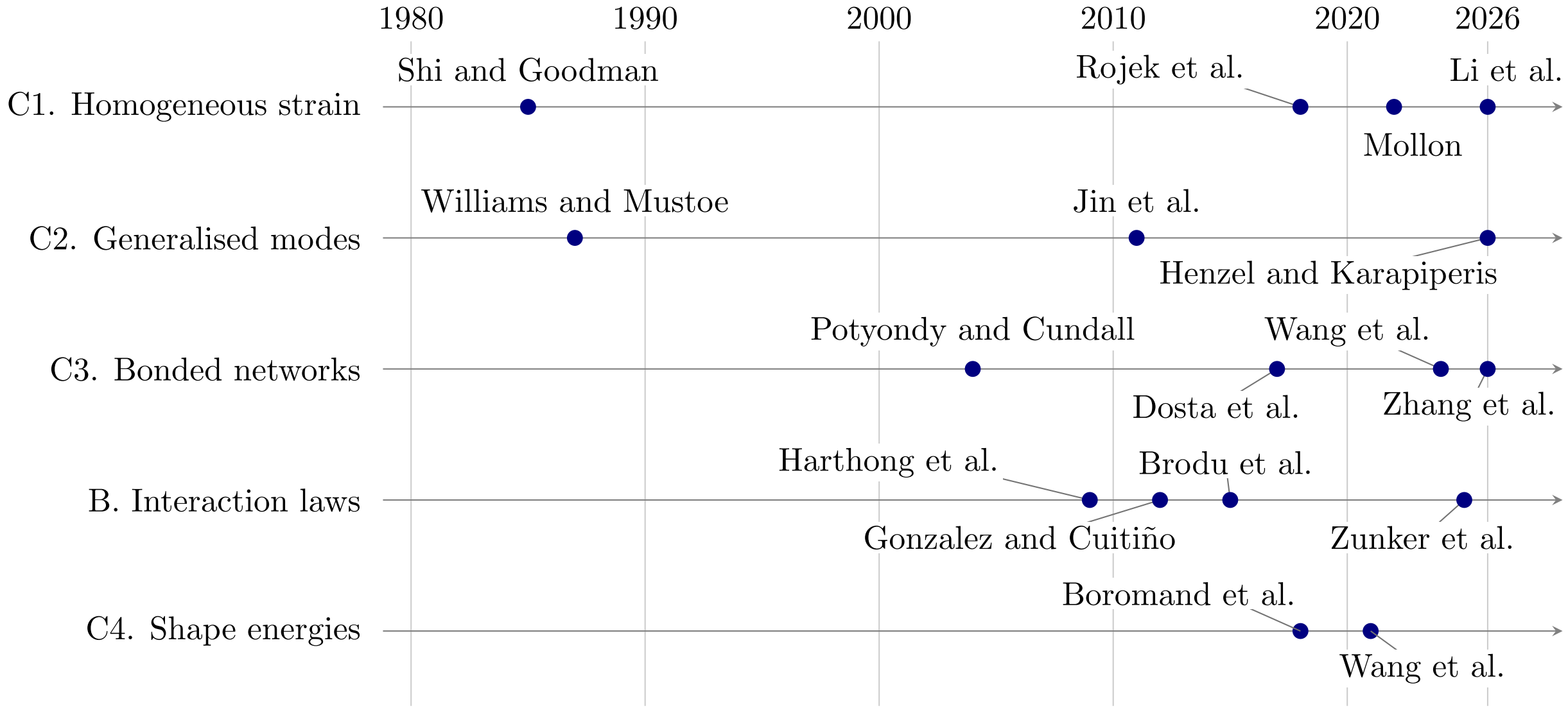

In the formulations of class C, additional degrees of freedom are introduced to describe the deformation of each particle. They are considered in the order of the classification: homogeneous strain (Section~\ref{sec:homogeneous}), generalised modes (Section~\ref{sec:modal}), bonded networks (Section~\ref{sec:networks}) and shape energies (Section~\ref{sec:shapeenergy}). Some of the developments leading to the present formulations are indicated in Fig.~\ref{fig:dates}.

\subsection{Homogeneous-strain formulations}
\label{sec:homogeneous}

A polygonal rock block and a soft spherical grain appear to have little in common. Yet the same first-order displacement approximation has been employed for both. The formulations in this subsection share one kinematic assumption. The displacement relative to the rigid motion is linear in the material coordinates, so that the strain is uniform within each particle. The additional degrees of freedom are therefore the strain components, three in two dimensions and six in three, or equivalently the principal extensions and the orientation of their axes. The overall shape of the particle follows directly from these variables, which is why the group is distinguished as C1 in Fig.~\ref{fig:classes}. Such a field cannot, however, flatten any part of the surface (Section~\ref{sec:affine}), so that each formulation supplements it by a separate treatment of the contact region.

The formulations differ in how the strain is determined, whether simultaneously with the contact constraints (Section~\ref{sec:dda}), quasistatically from the average stress (Section~\ref{sec:rojek}) or dynamically (Section~\ref{sec:sdem}), and in how the contact region is treated (Table~\ref{tab:affine}).

\subsubsection{Affine particle kinematics}
\label{sec:affine}

The simplest continuous displacement field which permits a change of shape of a particle is linear in the material coordinates. With the translation separated, the displacement may be written as
\begin{equation}
 \vect u=\vect A\vect X,\qquad
 \vect A=\tfrac12(\vect A+\vect A\trans)+\tfrac12(\vect A-\vect A\trans).
 \label{eq:affine}
\end{equation}
For an infinitesimal displacement the first term in the decomposition of $\vect A$ is the strain tensor and the second represents an infinitesimal rotation. If the latter is already included in the rigid rotation, only three additional strain components in two dimensions and six in three dimensions are required.

For finite deformation, an orientation-preserving affine transformation can be expressed in terms of the deformation gradient $\vect F_d$ as
\begin{equation}
 \vect x=\vect c+\vect F_d\vect X,\qquad
 \vect F_d=\vect R_p\vect U,\qquad
 \vect u_p=(\vect U-\vect I)\vect X ,
 \label{eq:polar}
\end{equation}
where $\vect U$ is the positive definite symmetric stretch tensor and $\vect u_p$ is measured in the polar frame. For an irregular grain the polar rotation $\vect R_p$ need not agree with the rotation defined by Eq.~\eqref{eq:frame}. If two principal stretches coincide, the corresponding individual directions become indeterminate although $\vect U$ remains well defined.

A sphere becomes an ellipsoid. No non-singular affine transformation can flatten even one finite portion of its surface. This observation accounts for the additional local approximations introduced in several homogeneous-strain formulations.

\subsubsection{Discontinuous deformation analysis}
\label{sec:dda}

In the first-order discontinuous deformation analysis (DDA) of Shi and Goodman~\cite{Shi1985} the incremental displacement referred to the block centre is, in two dimensions,
\begin{equation}
 \begin{pmatrix}u_x\\u_y\end{pmatrix}
 =
 \begin{pmatrix}u_0\\v_0\end{pmatrix}
 +\begin{pmatrix}
 \epsilon_x & \gamma_{xy}/2-\theta\\
 \gamma_{xy}/2+\theta & \epsilon_y
 \end{pmatrix}
 \begin{pmatrix}X\\Y\end{pmatrix},
 \label{eq:dda}
\end{equation}
where $(u_0,v_0)$ is the translation of the centre, $\theta$ the incremental rotation and $\gamma_{xy}$ the engineering shear strain. Block deformations and contact constraints are solved simultaneously, with the contact status revised as necessary~\cite{MacLaughlin2006}. The displacement approximation does not prescribe the solution procedure.

The designation DDA alone gives little indication of the kinematics employed for circular blocks. Ke and Bray~\cite{Ke1995} employed rigid discs, whereas Beyabanaki and Bagtzoglou~\cite{Bey2013} allowed them to deform. Spherical blocks were considered by Huang et al.~\cite{Huang2020}.

\subsubsection{Particle deformation determined from the average stress}
\label{sec:rojek}

Rojek et al.~\cite{Rojek2018,Rojek2021} separate the deformation associated with the average particle stress from the local indentation. For a particle of volume $V$ in static equilibrium without body forces or couples,
\begin{equation}
 \overline{\boldsymbol\sigma}
 =\frac{1}{V}\int_{\partial V}\vect t\otimes(\vect x-\vect c)\dd A
 \simeq \frac{1}{V}\sum_i\vect f_i\otimes(\vect x_i-\vect c).
 \label{eq:averagestress}
\end{equation}
Here $\vect t=\boldsymbol\sigma\vect n$ is the traction on the current surface and $\vect x_i$ the point of application of the resultant $\vect f_i$ on patch $i$. The first equality follows from equilibrium and the divergence theorem. Replacing each traction distribution by a force preserves symmetry of the stress only if the resultant moment vanishes. Contact couples and, in dynamics, the acceleration contribution require separate consideration.

For an isotropic linearly elastic particle, a homogeneous strain can then be calculated as
\begin{equation}
 \overline{\boldsymbol\epsilon}=
 \frac{1+\nu}{E}\overline{\boldsymbol\sigma}
 -\frac{\nu}{E}\mathop{\rm tr}(\overline{\boldsymbol\sigma})\vect I .
 \label{eq:averagestrain}
\end{equation}
Projection of the overall displacements onto the common normal gives the correction to the local approach. Since the forces enter Eq.~\eqref{eq:averagestress}, all the contacts are coupled.

The compression of a sphere with no lateral restraint is considered again. For a pair of forces of magnitude $F_z$ separated by approximately $2R$, where $R$ is the initial radius, Eq.~\eqref{eq:averagestress} gives $\overline{\sigma}_{zz}\simeq-2RF_z/V$. The resulting estimate of the outward equatorial displacement is
\begin{equation}
 u_r\simeq R\overline{\epsilon}_{xx}
     =\frac{2\nu R^2 F_z}{EV}=\frac{3\nu F_z}{2\pi ER}.
 \label{eq:equator}
\end{equation}
For $\nu=0$ this estimate vanishes. Zero average transverse strain, however, imposes no such restriction on a particular surface point.

The shortening due to the average strain is approximately $4R^2F_z/(EV)$. At a prescribed load, subtracting this contribution from the total shortening gives an estimate of the indentation to be shared between the platens. Fitting each local law to half the total shortening and subsequently adding the average strain contribution counts the latter twice.

A relationship with the modal approximation of Section~\ref{sec:residual} can be established in this particular case. For the infinitesimal deformation of a homogeneous linearly elastic particle under equilibrated surface tractions, the stress $\boldsymbol\sigma_a$ associated with an affine trial displacement is constant. Equating the internal and external virtual work for an arbitrary constant symmetric virtual strain $\boldsymbol\eta$ gives $V\boldsymbol\eta:\boldsymbol\sigma_a=V\boldsymbol\eta:\overline{\boldsymbol\sigma}$ by Eq.~\eqref{eq:averagestress}. Thus, provided that all six strain variations are admissible, the Ritz approximation gives precisely the strain in Eq.~\eqref{eq:averagestrain}. The use of an average stress alone in a contact calculation does not establish this equivalence.

For the bonded specimens of Rojek et al.~\cite{Rojek2021}, the assembly Poisson's ratio exceeded that for rigid particles when the particle value $\nu_p>0.25$ and was smaller for $\nu_p<0.25$ (their Fig.~22). This observation concerns the particle material. The restriction on a network discussed in Section~\ref{sec:calibration} has a different origin.

\subsubsection{Soft discrete element methods}
\label{sec:sdem}

For the large deformation of initially circular elastic particles, Mollon~\cite{Mollon2022} proposed the soft discrete element method (SDEM). A deformed disc is represented by a truncated ellipse. The ellipse describes the overall change in shape of the disc and the truncations account for the local contact regions. Two translations, a rigid rotation, two principal extensions and the orientation of the principal extension axes relative to the body provide the six coordinates of a particle.

A homogeneous deformation of the disc gives an ellipse, so that the flattening at a contact has to be represented separately. In SDEM this is achieved by truncating the ellipse and prescribing a law for the contact force, $F_n=E\,\varepsilon_n L_c$, in which $\varepsilon_n$ depends on the contact length and the mean normal gap through two constants calibrated against simulations of a single disc compressed isotropically between four walls~\cite{Mollon2022}. For $\nu<0.2$ the calibrated law underestimates the force by up to 15\% at very large compression. The inability of an affine field to develop a flat face is inherent in the kinematics. It does not, however, fix the error of a particular force law, which might be reduced by changing the local law or by recovering a local response without additional dynamical coordinates (Section~\ref{sec:condensation}). The extent to which a law determined under four equal loads is applicable to other arrangements of the contacts requires further investigation.

The range of validity of the material law is a further issue. In the calibration of the contact law the dimension of the box containing a single disc was reduced by up to about 40\% of the disc diameter for $\nu=0$. In a separate example the isotropic compaction of assemblies of about 1000 discs was continued to a mean stress of about $0.3E$, close to complete filling of the void space~\cite{Mollon2022}. Linearised elasticity was nevertheless retained, as the author notes, although finite strains are expected. The geometrical freedom to accommodate large distortion thus leaves open the range of validity of the linear elastic approximation.

Rotation of the material and a change of the principal directions can give the same orientation of the ellipse. The material velocities and kinetic energies may nevertheless differ.

Li et al.~\cite{Li2026} employ a truncated ellipsoid in three dimensions and determine contacts by a common normal construction. Three principal extensions and three parameters for their directions supplement the rigid coordinates. Changes of extension alter the moments of inertia and rotation contributes to the generalised forces for the extensions. Both effects enter the Lagrange--d'Alembert equations. An instructive check is to vary the arbitrary initial principal directions of an undeformed sphere under the same diametral load.

Li et al. assume a Hertz-type pressure distribution over the elliptical contact area and fit its maximum to finite element results for a single sphere under uniaxial, biaxial and isotropic compression~\cite{Li2026}. For the three arrangements considered, the values of the normalised maximum pressure $p_0(1-\nu^2)/E$ obtained for the different Poisson's ratios were represented by a common function of the normalised contact depth $\delta_n/r_0$. All three arrangements were symmetrical, and the accuracy of the same relation under unsymmetrical loading remains to be assessed. The volumetric and deviatoric parts of the strain energy are approximated separately, with coefficients determined for each Poisson's ratio.

Part of the approach may already be included in the change of shape and in the truncation, and an additional contact law has to allow for both. For porosity, the volumes removed by intersecting truncations cannot simply be added. The mass remains unchanged.

\begin{table}[tbp]\reviewtable
\caption{Some differences between formulations employing a first-order or homogeneous description of particle deformation. Rigid and deformation coordinates are counted separately. Contact histories and the geometrical data for individual truncations are excluded.}
\label{tab:affine}
\begin{tabularx}{\linewidth}{@{}p{.19\linewidth}LLL@{}}
\toprule
Formulation & Deformation variables & Contact geometry & Determination of deformation \\
\midrule
First-order DDA & 3 rigid and 3 strains in 2D, 6 rigid and 6 strains in 3D & Moved block faces, edges and vertices & Simultaneous solution for block increments with contact constraints \\
Rojek et al. & Rigid motion, strain calculated from stress & Global surface displacement and local approach & Constitutive evaluation coupled to contact forces \\
Mollon & 3 rigid and 3 deformation coordinates in 2D & Truncated ellipse & Dynamic equations for motion and extensions \\
Li et al. & 6 rigid and 6 deformation coordinates in 3D & Truncated ellipsoid & Variational equations including rotational coupling \\
\bottomrule
\end{tabularx}
\end{table}

The formulations in Table~\ref{tab:affine} can give the same overall dimensions for a small prescribed uniform strain. Agreement in local force or vibration frequency requires additional agreement in the contact approximation or the inertia assigned to deformation.

\subsection{Generalised modal formulations}
\label{sec:modal}

\subsubsection{Early developments}

The functions in Eq.~\eqref{eq:expansion} may be polynomials, vibration modes or displacement fields chosen to represent a particular loading. The term \emph{mode} is employed here in this general sense.

Williams and Mustoe~\cite{Williams1987} drew attention to the superposition of shear and rotation. For a plane particle centred at the origin the mass inner product of a unit infinitesimal rotation $(-Y,X)$ and a unit engineering shear $(Y,X)/2$ is
\begin{equation}
 \frac12\int_{V_0}\rho_0(X^2-Y^2)\dd V_0 .
 \label{eq:shear}
\end{equation}
For a uniform circular disc the integral vanishes. For a rectangular block of unequal side lengths with its sides parallel to the coordinate axes, it does not. The symmetry of a strain tensor and the mass orthogonality of the associated displacement field to a rigid rotation are therefore quite different properties. A projection onto the complement of the rigid modes can be employed when the conditions in Eq.~\eqref{eq:frame} are adopted. The concomitant change in the definition of the rotation must also be taken into consideration.

Pentland and Williams~\cite{Pentland1989} employed modal dynamics in computer graphics. The three-dimensional mode-deformable DEM of Jin et al.~\cite{Jin2011} allows small strains with large motions of rock blocks. Their bending example illustrates a variation of longitudinal strain across the block which no homogeneous strain can reproduce.

\subsubsection{Relationship with component mode synthesis}
\label{sec:cms}

In structural dynamics the interface between two components is generally known in advance. For two grains even the part of the surface on which a force will act may be unknown.

An elastic component with a known set of interface coordinates $\vect u_b$ is considered first. With the notation in Eq.~\eqref{eq:boundary}, the Craig--Bampton approximation~\cite{Craig1968} to its internal displacements has the form
\begin{equation}
 \vect u_a=-\vect K_{aa}^{-1}\vect K_{ab}\vect u_b+
                 \boldsymbol\Phi_a\vect q_a .
 \label{eq:cb}
\end{equation}
The first term alone gives the static response to prescribed interface displacements in the absence of interior loads. The columns of $\boldsymbol\Phi_a$ are normal modes with the interface fixed. Selecting the whole surface as interface may leave a large problem for each grain.

In free-interface synthesis, MacNeal~\cite{MacNeal1971} and Rubin~\cite{Rubin1975} supplement free vibration modes by responses to attachment forces, accounting for the static flexibility of omitted modes. On formation of a new contact, Eq.~\eqref{eq:generalised} supplies the additional generalised force. Whether a further attachment response is required depends on the compliance already represented at this point.

\subsubsection{Variational formulation and evolving level sets}
\label{sec:modal-ls}

Henzel and Karapiperis~\cite{Henzel2026} separate the selection of the deformation modes from the level set description of the changing geometry. Both analytical and numerically determined fields can be employed.

Some of the implications of this formulation can be illustrated by using Eqs.~\eqref{eq:position} and~\eqref{eq:expansion}. Denote the angular velocity expressed in the particle frame by $\boldsymbol\omega$, so that $\dot{\vect R}\vect y=\vect R(\boldsymbol\omega\times\vect y)$ for any fixed vector $\vect y$. For a fixed material basis, the kinetic energy is
\begin{equation}
 T=\frac12 m_p|\dot{\vect c}|^2+
 \frac12\int_{V_0}\rho_0
 \left|\boldsymbol\omega\times(\vect X+\boldsymbol\Phi\vect q)
                     +\boldsymbol\Phi\dot{\vect q}\right|^2\dd V_0 ,
 \label{eq:kinetic}
\end{equation}
where $m_p$ is the mass of the particle and the first condition in Eq.~\eqref{eq:frame} has been employed. The rotational inertia varies with $\vect q$. Even if the second condition in Eq.~\eqref{eq:frame} holds, a term involving the product of the angular velocity, the deformation and the deformation rate may remain.

For a strain energy $U(\vect q)$, the equations associated with the deformation coordinates in a Lagrange--d'Alembert formulation are
\begin{equation}
 \frac{\dd}{\dd t}\left(\frac{\partial T}{\partial\dot{\vect q}}\right)
 -\frac{\partial T}{\partial\vect q}+
 \frac{\partial U}{\partial\vect q}=\vect Q ,
 \label{eq:lagrange}
\end{equation}
with the contact contribution to $\vect Q$ given by Eq.~\eqref{eq:generalised}. For small motions about a stationary stress-free state, the modal mass is $\int_{V_0}\rho_0\boldsymbol\Phi\trans\boldsymbol\Phi\dd V_0$ and the stiffness is the Hessian of $U$. A mode extracted from a nonlinear analysis need not have a linear restoring force.

The evolution of the particle boundary can be considered as follows. Let $\psi_0(\vect X)=0$ define the original surface and let $\vect y=\boldsymbol\chi_q(\vect X)=\vect X+\boldsymbol\Phi(\vect X)\vect q$. Provided that the deformation is invertible, the current zero level set in the particle frame is specified by
\begin{equation}
 \psi_q(\vect y)=\psi_0(\boldsymbol\chi_q^{-1}(\vect y))=0 .
 \label{eq:level}
\end{equation}
Even if $\psi_0$ is a signed distance function, $\psi_q$ generally is not. Under a uniform extension by a factor $s$ the physical distance is $s\psi_0(\vect y/s)$. Locating the zero and determining a penetration depth are thus separate operations.

In the compression of 27 spheres in a cube~\cite{Henzel2026} the same single-sphere finite element solution supplied the compaction mode and, by symmetry, the comparison wall force. Removing one corner sphere would change the loading of its neighbours and provide a test of the transferability of the mode. The contribution of the local law in the level set calculation~\cite{Kawamoto2016} would also have to be assessed.

\subsubsection{Selection and construction of deformation modes}
\label{sec:basis}

The use of normal modes of a free elastic particle is now considered. On removal of the rigid modes, let $\boldsymbol\phi_\alpha$ be mass-normalised eigenvectors with angular frequencies $\omega_\alpha$ of a discretised reference problem. For an equilibrated static load $\vect f$, the displacement at a particular point in a specified direction, represented by the linear functional $\vect l\trans$, is
\begin{equation}
 \vect l\trans\vect u=\sum_\alpha
 \frac{(\vect l\trans\boldsymbol\phi_\alpha)
       (\boldsymbol\phi_\alpha\trans\vect f)}{\omega_\alpha^2}.
 \label{eq:modal-output}
\end{equation}
The denominator favours low frequencies. The two factors in the numerator involve the spatial distribution of the load and the location of the required displacement. For a highly localised force, a considerable number of modes may contribute to the displacement at the point of application even though a few modes give a satisfactory approximation at a remote point.

Retaining part of a group of spherical modes with the same eigenvalue~\cite{Lamb1881} can introduce a spurious directional dependence. Rotating the load relative to the basis should leave the axial compliance of an isotropic sphere unchanged.

\begin{table}[tbp]\reviewtable
\caption{Construction of a deformation space for a single particle. The comparisons refer to the loading used to select the functions and the loading subsequently encountered in an assembly.}
\label{tab:modes}
\begin{tabularx}{\linewidth}{@{}LLL@{}}
\toprule
Basis & Information used in construction & Independent check \\
\midrule
Analytical fields & Shape and anticipated mechanism, e.g. bending & Response under an eccentric or differently oriented load \\
Free vibration modes & Mass and tangent stiffness of the unloaded grain & Static indentation and rotational completeness of repeated modes \\
Static load responses & Equilibrated forces on selected patches & Contact migration and changes of patch size \\
Fixed-interface reduction & Prescribed connection coordinates & Cost of enlarging the prospective interface \\
Free-interface reduction & Free modes and residual attachment responses & Omitted compliance at a newly loaded point \\
Numerical snapshots & Displacement fields from selected load histories & Loading paths excluded from the construction \\
\bottomrule
\end{tabularx}
\end{table}

For the numerical bases in Table~\ref{tab:modes}, the expense of generating solutions~\cite{Benner2015,Balajewicz2016} may be recovered for repeated shapes. For individually scanned particles this is less likely. A small mean displacement error over the particle gives no assurance concerning the minimum gap.

\subsubsection{Local deformation and explicit contact laws}
\label{sec:residual}

Several formulations combine a reduced description of the particle as a whole with an explicit law for the local indentation: a homogeneous strain with a local law~\cite{Rojek2018,Rojek2021} or with calibrated truncations~\cite{Mollon2022,Li2026}, and deformation modes with contact springs~\cite{Williams1987,Jin2011} or with a level set contact law~\cite{Henzel2026,Kawamoto2016}. Since a homogeneous strain is itself a modal approximation (Section~\ref{sec:classes}), the following argument applies to both. What such a law should represent is first examined for a linearised problem.

Let $\vect K$ be the positive definite elastic stiffness with the rigid modes removed. The columns of $\vect B$ define a set of prescribed, consistently supported or equilibrated load patterns. For a vector of load magnitudes $\vect p$, the load is $\vect B\vect p$ and the work-conjugate displacements are $\vect B\trans\vect u$. For a conforming approximation $\vect u_m=\vect V\vect q$ of full column rank, the reference and reduced compliances are
\begin{equation}
 \vect C=\vect B\trans\vect K^{-1}\vect B,\qquad
 \vect C_m=\vect B\trans\vect V(\vect V\trans\vect K\vect V)^{-1}
                         \vect V\trans\vect B .
 \label{eq:compliances}
\end{equation}
From $\vect V\trans\vect K(\vect u-\vect u_m)=\vect 0$ it follows immediately that
\begin{equation}
 \vect p\trans(\vect C-\vect C_m)\vect p
 =(\vect u-\vect u_m)\trans\vect K(\vect u-\vect u_m)\geq0.
 \label{eq:residual}
\end{equation}
Thus the residual compliance is positive semidefinite under the above assumptions. This inequality for the elastic work gives no information on dissipation. If different material approximations, load distributions or boundary conditions are employed in the two calculations, this conclusion need no longer hold.

In particular, the difference of the energies supplies a test for an approximation proposed for the local indentation. Suppose that an axial load and a transverse load are applied separately and then together, the prescribed patches being maintained. Even if the additional energy required for each load separately has been reproduced by an independent spring, the change of energy on superposing the loads involves the mutual work. No choice of the two spring constants can supply a missing mutual term whilst preserving the two separate results.

The residual is the flexibility still required for the prescribed load patterns. When the trial space is spanned by free modes it is the residual flexibility of free-interface component mode synthesis~\cite{MacNeal1971,Rubin1975} (Section~\ref{sec:cms}), and for a general trial space the correspondence is an analogy. The additional compliance supplied by independent springs is diagonal in the chosen contact coordinates, although the retained global part may already couple the contacts. Appreciable off-diagonal terms of the residual cannot therefore be recovered. Even a diagonal correction determined for one load may be inadequate at another since the Hertz patch changes size. In the enriched spectral discrete element method (eS-DEM)~\cite{Feng2026GCM} the local functions are made orthogonal to the retained modes in the elastic energy, so that the part already represented is removed by construction (Section~\ref{sec:resolution}).

\subsection{Bonded network models}
\label{sec:networks}

\subsubsection{Bonded constituents}

Bonding small spheres together retains the contact search for spheres whilst permitting relative motion within a grain. For a circular elastic bond~\cite{Potyondy2004_BondedParticle}, axial and shear stiffnesses are proportional to its area and bending and torsional stiffnesses to its second and polar moments of area. Doubling the radius at fixed stiffnesses per unit area increases these contributions fourfold and sixteenfold respectively. An ordinary contact acting in parallel during compression contributes further stiffness.

Dosta et al.~\cite{Dosta2017} investigated the compaction of bonded particles. In the single-sphere compression test of Giannis et al.~\cite{Giannis2023}, the axial force curves for 819 and 1322 constituents were practically coincident. This observation gives no estimate of the error for the 545 constituents subsequently adopted. The axial measurements attributed by the authors to Tatara~\cite{Tatara1989} are discussed in Section~\ref{sec:predictive}.

Convergence of the axial force alone gives no estimate of the error in lateral expansion. A law fitted to the complete grain and then applied at the exposed constituents may include the network compliance a second time.

\subsubsection{Internal skeletons and surface meshes}

Wang et al.~\cite{Wang2024Skeleton} constructed the surface by Minkowski addition and the interior by a chain-linked skeleton. A force on a triangular, cylindrical or spherical portion is transferred to three, two or one nodes respectively. The interpolation of a surface displacement determines the work-equivalent transfer of force to the skeleton, as in Eq.~\eqref{eq:generalised}. In their compression of irregular grains in a deformable container (their Fig.~26), both grain and container contribute to the overall compliance. The change of container diameter would help separate the two contributions.

\subsubsection{Determination of the bond parameters}
\label{sec:calibration}

For a particle made of a material with given elastic properties, the determination of the corresponding bond properties is a fundamental problem. A network of unstressed central springs is considered first. For a spring $b$ of length $l_b$, stiffness $k_b$ and unit direction $\vect n_b$, the extension under a prescribed homogeneous infinitesimal strain $\boldsymbol\epsilon$ is $l_b\vect n_b\cdot\boldsymbol\epsilon\vect n_b$. If all the nodes follow the imposed affine motion, the strain energy per unit volume is
\begin{equation}
 W=\frac{1}{2V}\sum_b k_b l_b^2
        (\vect n_b\cdot\boldsymbol\epsilon\vect n_b)^2 .
 \label{eq:lattice}
\end{equation}
Each spring is counted once. The corresponding stiffness components are
\begin{equation}
 C_{ijkl}=\frac{1}{V}\sum_b k_b l_b^2 n_{bi}n_{bj}n_{bk}n_{bl}.
 \label{eq:cauchy}
\end{equation}
The right hand side is invariant under any permutation of the four indices. Consequently $C_{1122}=C_{1212}$, which for a three-dimensional isotropic material gives the Cauchy relation $\lambda=\mu$ between the Lam\'e constants and hence $\nu=1/4$.

This simple derivation identifies the restrictions under which the result holds~\cite{OstojaStarzewski2002}. In particular the displacement of every interior node has been prescribed. If the interior nodes are allowed to relax, elimination of their displacements introduces a correction of the form in Eq.~\eqref{eq:schur}. The additional index symmetry in Eq.~\eqref{eq:cauchy} is then no longer guaranteed. The value $1/4$ should therefore not be regarded as a universal property of all bonded particle models.

Beam actions~\cite{Andre2012} or a dependence on the surrounding stress~\cite{Celigueta2017} permit additional control of the elastic constants. A tessellation~\cite{Bolander1998} supplies geometrical weights for individual connections.

\begin{table}[tbp]\reviewtable
\caption{Determination of the internal response of a bonded particle. The last column gives examples of tests additional to those used to assign the parameters.}
\label{tab:networks}
\begin{tabularx}{\linewidth}{@{}LLL@{}}
\toprule
Construction or procedure & Basis of parameter determination & Further test \\
\midrule
Central springs & Axial stiffness and directional distribution & Bulk and shear response after internal relaxation \\
Beam bonds & Axial, shear, bending and torsional stiffnesses & Bending and indentation at different resolutions \\
Stress-dependent bonds & Local deformation and neighbourhood stress & Non-uniform stress near a free surface \\
Linearised network & Tangent response of the assembled connections & Finite rotations and changes of contact \\
Energy equivalence & Strain energies for prescribed fields & Localised loading outside the fitted fields \\
Tessellated network & Geometrical weights and material constants & Rotation of the same load relative to the network \\
\bottomrule
\end{tabularx}
\end{table}

Several sets of bond properties may fit the same tests. Among the procedures in Table~\ref{tab:networks}, linearisation~\cite{Jarolin2021} avoids repeated dynamic relaxation. Qu et al.~\cite{Qu2022} employed equivalence of the network and continuum strain energies.

Let $\vect P$ contain the prescribed nodal displacement patterns. Equal energies for every linear combination require equality of the projected matrices $\vect P\trans\vect K\vect P$. Testing each pattern alone determines only their diagonal entries. Even the complete projected matrix leaves the stiffness for other deformations, including local indentation, undetermined.

In the Voronoi construction of Zhang et al.~\cite{Zhang2026Bonded} the elastic modulus was prescribed. The extension of a rod under its own weight could therefore be employed to assess the accuracy of the approximation on refinement.

Refinement changes both connectivity and surface roughness. Rotating the discretisation of a nominally isotropic sphere at fixed material parameters reveals its effect on the initial contact stiffness. With overlapping constituents, summing their individual masses at the material density counts the common volume more than once. The mass, inertia and unloaded diameter should all be checked on refinement.

\subsection{Shape energies}
\label{sec:shapeenergy}

In the bubble model of Durian~\cite{Durian1995} deformation enters through interactions between overlapping particles. In the deformable polygons of Boromand et al.~\cite{Boromand2018_DeformablePolygons,Boromand2019}, the vertices themselves have independent displacements.

For illustration, an energy for a polygon can be constructed in the form
\begin{equation}
 U_s=\tfrac12 k_A(A-A_0)^2+
     \tfrac12\sum_e k_e(l_e-l_e^0)^2+U_{\rm bend},
 \label{eq:polygon}
\end{equation}
where $A$ and $l_e$ are area and edge lengths and the superscript or subscript zero denotes the reference state. Changing one vertex changes the area contribution to the forces at the other vertices. A separate contact potential must allow for the deformation already represented in $U_s$.

In three dimensions, Wang et al.~\cite{Wang2021_DeformableParticles3D} employed triangulated polyhedral surfaces with contributions associated with volume, surface area and curvature. The influence of shape freedom on the collective mechanical and vibrational properties of jammed packings is of particular interest~\cite{Treado2021}. An area or volume constraint alone leaves many possible changes of shape. The stiffness assigned to these changes can have a pronounced effect on the low frequency modes of the assembly.

Trivino et al.~\cite{Trivino2026} combined a deformable shell with a uniform core stiffness in two dimensions. Increasing this stiffness in diametral compression reduced the change in area and favoured the formation of flat faces. These results illustrate the importance of the interior constraint. For a solid grain the correspondence with the shear response of the interior still has to be established independently.

The internal descriptions differ in what they offer and in what limits them. A homogeneous strain requires few additional variables but cannot flatten the surface. Generalised modes represent any deformation within the retained space, but accurately only where that space represents the response for the load and the point considered. Bonded networks retain the contact detection for spheres at the cost of many constituents and the identification of bond parameters. Shape energies control area or volume directly, but their correspondence with the response of a solid interior has still to be established.

With each of the above descriptions the position of a point on the surface can, in principle, be determined from the internal variables and the rigid-body motion of the particle. How well the displacement is represented depends both on the distribution of the loads and on the part of the surface under consideration. Of particular interest is the accuracy required at a point which is about to come into contact with another particle.

\section{Comparative assessment of existing approaches}
\label{sec:comparison}

The approaches of Sections~\ref{sec:continuum}--\ref{sec:internal} are compared here, and their principal advantages and limitations are summarised at the beginning of Section~\ref{sec:challenges}.

\subsection{Deformation at an existing and a prospective contact}
\label{sec:scales}

Suppose that the force required to compress the sphere in Fig.~\ref{fig:clearance} to a given height has been obtained by each of the methods reviewed. The lateral walls are to be placed as close to the compressed sphere as possible without disturbing it. Their required separation has then to be determined from each description.

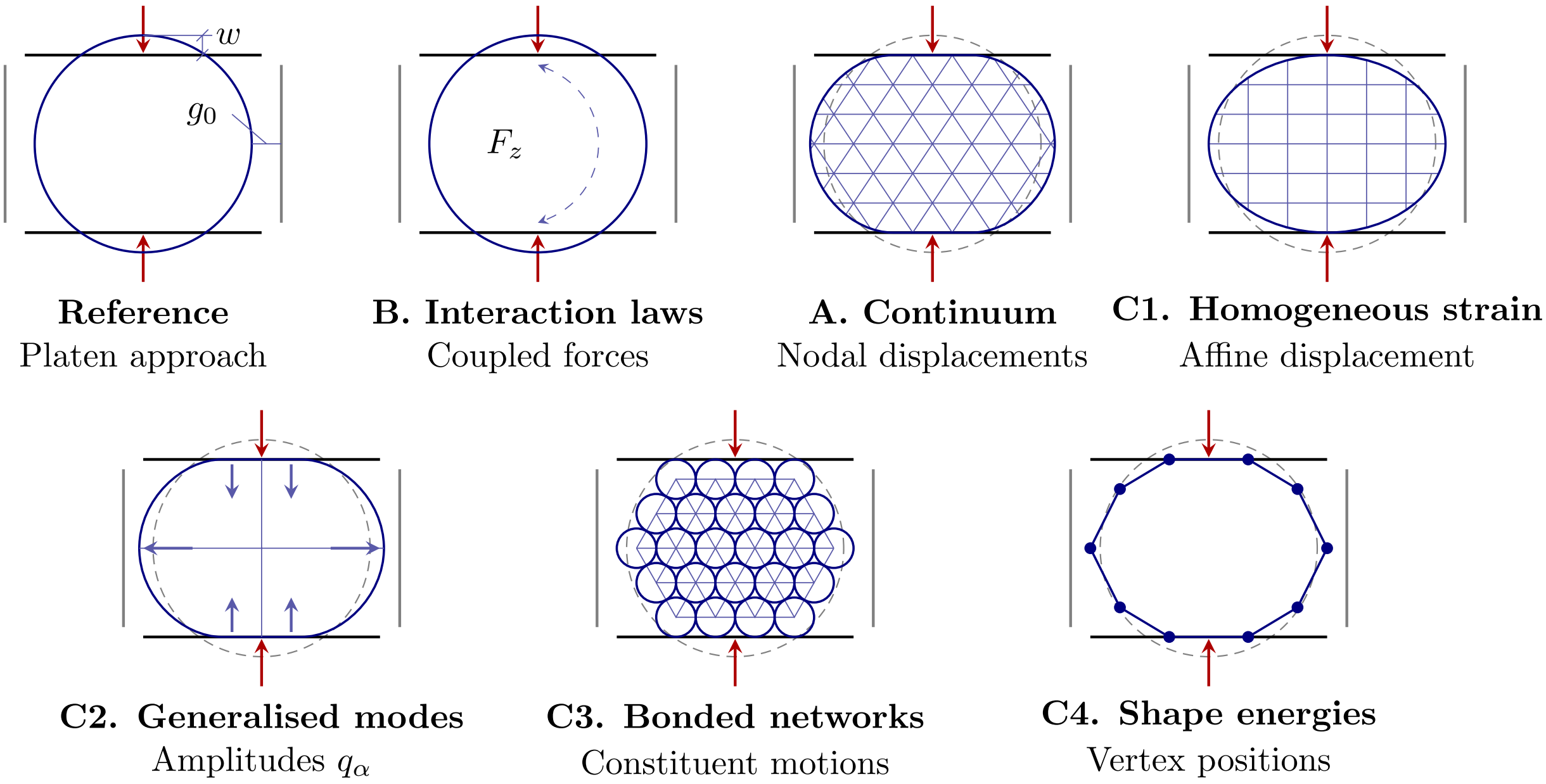
\begin{figure}[!htbp]
\centering
\resizebox{\linewidth}{!}{%
\begin{tikzpicture}[x=1mm,y=1mm,>=stealth,font=\small,
   edge/.style={draw=blue!50!black,line width=.65pt},
   detail/.style={draw=blue!48!black!65,line width=.32pt},
   load/.style={draw=red!68!black,->,line width=.8pt}]
\newcommand{\fixture}[2]{%
 \draw[gray,densely dashed] (0,0) circle (11);
 \foreach \i in {-1,1}{
  \draw[gray,thick] (14*\i,-8)--(14*\i,8);
  \draw[black,thick] (-12,9*\i)--(12,9*\i);
  \draw[load] (0,14*\i)--(0,9.2*\i);}
 \node at (0,-17) {\textbf{#1}};
 \node at (0,-21.7) {#2};}
\def\bulged{(-4,9)--(4,9) .. controls (8,9) and (12.4,5) .. (12.4,0)
 .. controls (12.4,-5) and (8,-9) .. (4,-9)--(-4,-9)
 .. controls (-8,-9) and (-12.4,-5) .. (-12.4,0)
 .. controls (-12.4,5) and (-8,9) .. cycle}
\begin{scope}
 \fixture{Reference}{Platen approach}
 \draw[edge] (0,0) circle (11);
 \draw[detail] (6,11)--(6,9) (5.4,10.4)--(6.6,11.6) (5.4,8.4)--(6.6,9.6);
 \node[right] at (6,10.9) {$w$};
 \draw[detail] (11,0)--(14,0) (12.5,0)--(9,3);
 \node[left] at (9,3) {$g_0$};
 \draw[detail] (0,11)--(7,11);
\end{scope}
\begin{scope}[shift={(40,0)}]
 \fixture{B. Interaction laws}{Coupled forces}
 \draw[edge] (0,0) circle (11);
 \draw[detail,<->,dashed] (0,8) .. controls (8,5) and (8,-5) .. (0,-8);
 \node[left] at (0,0) {$F_z$};
\end{scope}
\begin{scope}[shift={(80,0)}]
 \fixture{A. Continuum}{Nodal displacements}
 \begin{scope}
  \clip \bulged;
  \foreach \i in {-3,...,3}{
   \draw[detail] (-13,3*\i)--(13,3*\i);
   \draw[detail] (4*\i-6,-9)--(4*\i+6,9);
   \draw[detail] (4*\i+6,-9)--(4*\i-6,9);}
 \end{scope}
 \draw[edge] \bulged;
\end{scope}
\begin{scope}[shift={(120,0)}]
 \fixture{C1. Homogeneous strain}{Affine displacement}
 \begin{scope}
 \clip (0,0) ellipse (12 and 9);
 \foreach \i in {-2,...,2}{
  \draw[detail] (-13,3*\i)--(13,3*\i);
  \draw[detail] (4*\i,-9)--(4*\i,9);}
 \end{scope}
 \draw[edge] (0,0) ellipse (12 and 9);
\end{scope}
\begin{scope}[shift={(12,-41)}]
 \fixture{C2. Generalised modes}{Amplitudes $q_\alpha$}
 \draw[edge] \bulged;
 \draw[detail] (-12.4,0)--(12.4,0) (0,-9)--(0,9);
 \foreach \i in {-1,1}{
  \draw[detail,->,thick] (7*\i,0)--(12*\i,0);
  \draw[detail,->,thick] (3*\i,8.5)--(3*\i,5);
  \draw[detail,->,thick] (3*\i,-8.5)--(3*\i,-5);}
\end{scope}
\begin{scope}[shift={(60,-41)}]
 \fixture{C3. Bonded networks}{Constituent motions}
 \foreach \j in {-1,1}{
  \draw[detail] (-6,7*\j)--(6,7*\j) (-8,3.5*\j)--(8,3.5*\j);
  \foreach \i in {-6,-2,2,6}{
   \draw[detail] (\i-2,3.5*\j)--(\i,7*\j)--(\i+2,3.5*\j);}
  \foreach \i in {-8,-4,0,4,8}{
   \draw[detail] (\i-2,0)--(\i,3.5*\j)--(\i+2,0);}}
 \draw[detail] (-10,0)--(10,0);
 \foreach \i in {-10,-6,...,10}{\draw[edge] (\i,0) circle (2);}
 \foreach \j in {-1,1}{
  \foreach \i in {-6,-2,2,6}{\draw[edge] (\i,7*\j) circle (2);}
  \foreach \i in {-8,-4,0,4,8}{\draw[edge] (\i,3.5*\j) circle (2);}}
\end{scope}
\begin{scope}[shift={(108,-41)}]
 \fixture{C4. Shape energies}{Vertex positions}
 \draw[edge] (-4,9)--(4,9)--(9,6)--(12,0)--(9,-6)--(4,-9)--(-4,-9)--(-9,-6)--(-12,0)--(-9,6)--cycle;
 \foreach \i in {-1,1}{
  \fill[blue!50!black] (12*\i,0) circle (.6);
  \foreach \j in {-1,1}{\fill[blue!50!black] (4*\i,9*\j) circle (.6) (9*\i,6*\j) circle (.6);}}
\end{scope}
\end{tikzpicture}}
\caption{Alternative representations of a particle at the same platen separation and initial lateral clearance. The broken circle indicates the initial boundary. The solid outlines illustrate the geometries employed for contact detection. A force correction with unchanged geometry is selected for B. The representations may be combined. The sketches give no quantitative comparison of lateral expansion.}
\label{fig:comparison}
\end{figure}

For a bonded cluster the two extreme points of its constituent surfaces in the direction concerned are required. For a homogeneous strain the width follows from the strain components. A nonlocal law may already include the effect of one platen on the displacement at the other, yet require a further calculation at the equator. Figure~\ref{fig:comparison} illustrates the distinction.

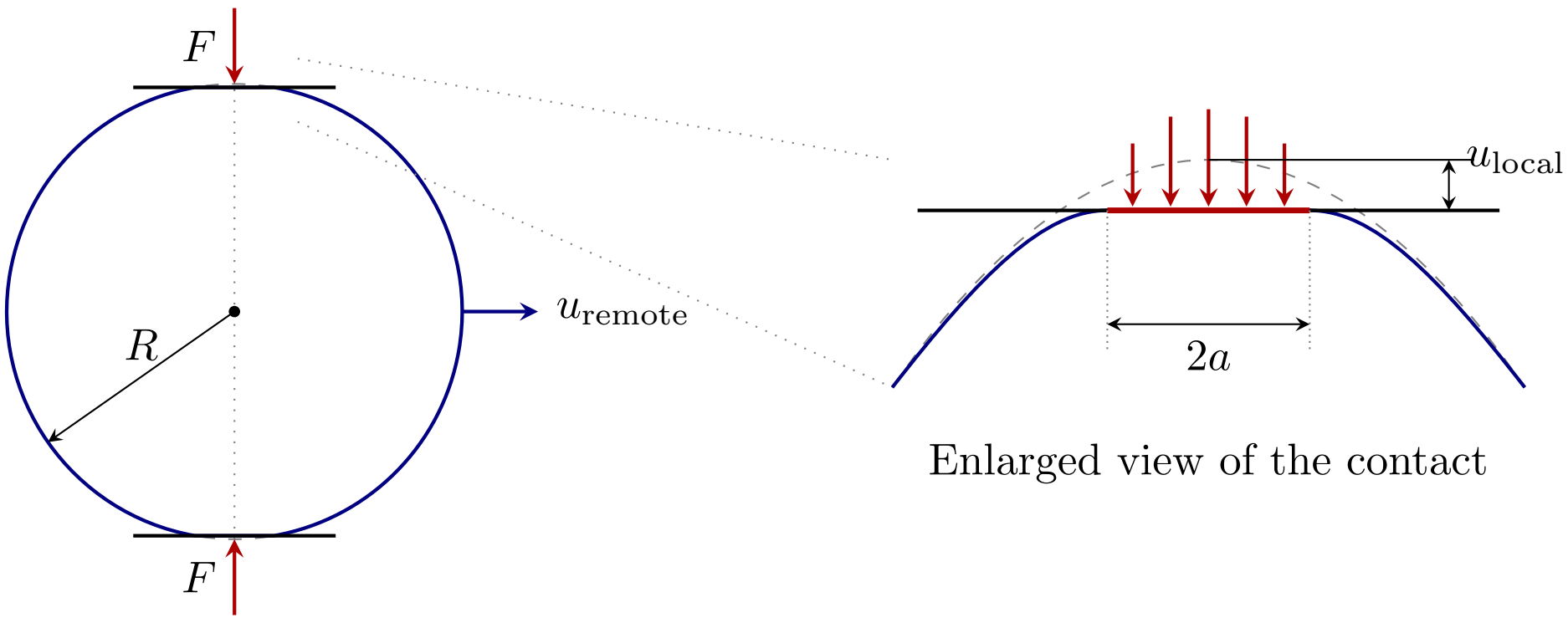
\begin{figure}[!htbp]
\centering
\begin{tikzpicture}[x=1mm,y=1mm,>=stealth,font=\small,
 surface/.style={draw=blue!50!black,thick}, force/.style={draw=red!68!black,thick,->}]
\draw[gray,dashed] (0,0) circle (18);
\draw[surface] (80:18) arc (80:-80:18)--(-100:18) arc (-100:-260:18)--cycle;
\draw[gray,dotted] (0,-18)--(0,18);
\foreach \i in {-1,1}{
 \draw[thick] (-8,17.73*\i)--(8,17.73*\i);
 \draw[force] (0,24*\i)--(0,18*\i) node[midway,left] {$F$};}
\draw[->] (0,0)--(215:18) node[midway,above] {$R$};
\fill (0,0) circle (.45);
\draw[surface,->] (18,0)--(24,0) node[right,black] {$u_{\rm remote}$};
\draw[gray,dotted] (5,20)--(52,12) (5,15)--(52,-6);
\draw[gray,dashed] (52,-6) parabola bend (77,12) (102,-6);
\draw[surface] (52,-6) .. controls (59,3) and (64,8) .. (69,8)--(85,8)
 .. controls (90,8) and (95,3) .. (102,-6);
\draw[thick] (54,8)--(100,8);
\draw[red!68!black,line width=1.3pt] (69,8)--(85,8);
\foreach \i in {-6,-3,0,3,6}{
 \draw[force] (77+\i,{8+sqrt(64-\i*\i)})--(77+\i,8.3);}
\draw[gray,densely dotted] (69,8)--(69,-3) (85,8)--(85,-3);
\draw[<->] (69,-1)--(85,-1) node[midway,below] {$2a$};
\draw[thin] (77,12)--(98,12);
\draw[<->] (96,8)--(96,12) node[right] {$u_{\rm local}$};
\node at (77,-12) {Enlarged view of the contact};
\end{tikzpicture}
\caption{Two length scales associated with the deformation of an elastic sphere. The radius $a$ is characteristic of the loaded region. The distance of the equator from either load is of the order of the radius $R$ of the particle. The displacements are exaggerated.}
\label{fig:scales}
\end{figure}

The displacements close to a small loaded region and remote from it scale differently with the size of the region. For the two opposite loads $F$ in Fig.~\ref{fig:scales}, the stress over a small contact of radius $a$ is of order $F/a^2$. The associated strain acts over a distance of order $a$. Applying the same argument to a section through the centre of the sphere of radius $R$ gives, for $a\ll R$,
\begin{equation}
 u_{\mathrm{local}}\sim\frac{F}{Ea},\qquad
 u_{\mathrm{remote}}\sim\frac{F}{ER},\qquad
 \frac{u_{\mathrm{remote}}}{u_{\mathrm{local}}}\sim\frac{a}{R}.
 \label{eq:scales}
\end{equation}
Here $E$ is Young's modulus. The coefficients omitted in Eq.~\eqref{eq:scales} depend, amongst other things, on Poisson's ratio and the position and direction in which the displacement is measured. A particular component may even vanish by symmetry. The estimates are consistent with the distance dependence of the elastic half-space solution~\cite{Johnson1985} and the finite dimensions of the sphere~\cite{TitovichNorris2012}.

If the local displacement alone is required, the remote contribution may be negligible. In deciding whether a third body will be reached, it is the remote displacement which has to be compared with the clearance. Refining the solution over the loaded patch alone need not improve this comparison.

Table~\ref{tab:capabilities} indicates how the separation required depends on the description adopted. There is no necessary order of increasing accuracy in the table. An increase in effective radius gives a new width immediately, whereas the solution of a coupled set of contact equations need not yield a width at all. However, a change of radius independent of direction would give the same increase along two transverse axes even if only one were restrained.

\begin{table}[!ht]\reviewtable
\caption{Information required to locate a new contact. The restrictions refer to the particular approximation indicated.}
\label{tab:capabilities}
\begin{tabularx}{\linewidth}{@{}>{\raggedright\arraybackslash}p{34mm}LL@{}}
\toprule
Representation & Position of the free surface & What remains to be established \\
\midrule
Rigid, independent laws & Original surface in the current rigid position & A local force fit supplies no free expansion \\
A. Continuum & Field solution or boundary recovery & Resolution of a small gap away from the loaded patch \\
B. Interaction laws & Influence at a prospective point or an effective geometry & Dependence on the direction of loading and extent of the search \\
C1. Homogeneous strain & Affine image, with truncation in some formulations & Local deviation from the affine displacement \\
C2. Generalised modes & Displacement in the retained space & Error for loads outside those used to construct the modes \\
C3. Bonded networks & Exposed constituents or an attached surface & Sensitivity to network orientation and surface roughness \\
C4. Shape energies & Current positions of boundary points & Correspondence with the interior response of a solid grain \\
\bottomrule
\end{tabularx}
\end{table}

\subsection{Mechanical and energetic consistency}
\label{sec:consistency}

On subjecting the loaded system, including the loading devices, to a common rigid motion, the gaps, elastic energy and force components in the rotated axes should remain unchanged. In transferring forces from the surface to internal nodes, both the resultant and its moment have to be preserved. Equal and opposite forces applied at different points may leave an unbalanced couple.

A further test can be made after the lateral walls have come into contact with the sphere. Let $\delta_z$ and $\delta_x$ denote the additional reductions in the separations of the two pairs of planes. On a smooth elastic branch, let $U$ be the strain energy after equilibration of all the remaining degrees of freedom. With the sign convention adopted in Section~\ref{sec:clearance},
\begin{equation}
 F_i=\frac{\partial U}{\partial\delta_i},\qquad
 K_{ij}=\frac{\partial F_i}{\partial\delta_j}
       =\frac{\partial^2U}{\partial\delta_j\,\partial\delta_i}
       =K_{ji},\qquad i,j=x,z .
 \label{eq:reciprocity}
\end{equation}
The change in lateral reaction on reducing the height, or the change in axial reaction on bringing the walls closer together, can thus be measured. These two changes in reaction per unit closure can then be compared, both as regards their equality and as regards their magnitude and sign. Independent elastic contacts on the centred sphere give zero for both and satisfy reciprocity exactly.

Both pairs of contacts must remain active in this test. During Coulomb sliding a change of normal force alters the limiting tangential force, whilst a tangential displacement need have no effect on the normal force. Symmetry can no longer be required in general. Even in elasticity, symmetry at one configuration gives no assurance concerning the work over a finite cycle. For a dynamic calculation the internal kinetic energy must also be included.

\subsection{Predictive capabilities}
\label{sec:predictive}

\subsubsection{Compression of a single sphere}

For the unconfined sphere, a particularly simple numerical experiment would be to assign to each platen contact the law $F(w)=F_z(2w)$, where $F_z$ is the measured force as a function of the total closure and $w$ is the approach at one platen. By symmetry $w=\Delta/2$ and the entire measured axial loading curve is reproduced exactly. With the original spherical geometry, the distance to each lateral wall remains $g_0$ throughout. Increasing the accuracy with which the force curve is fitted cannot improve the prediction of the first lateral contact.

Suppose instead that the computed outward displacement is $u_r(\Delta)+e_r(\Delta)$. For a simple root of Eq.~\eqref{eq:gap}, the first-order error in the predicted closure is
\begin{equation}
 \widehat{\Delta}_*-\Delta_*\simeq
 -\frac{e_r(\Delta_*)}{u'_r(\Delta_*)}.
 \label{eq:onset-error}
\end{equation}
The inverse slope is a measure of the sensitivity of first touch to an error in lateral displacement. If the slope vanishes, the linear estimate ceases to apply.

For an elastic sphere of radius 0.1~mm, $E=6.1$~GPa and $\nu=0.30$, Constandinou et al.~\cite{Constandinou2022} obtained differences of 3.8, 8.0 and 11.0\% between the Hertz and finite element forces at total axial strains of 1, 3 and 5\%, respectively. The differences on mesh refinement were of order 0.1--0.2\%.

Of particular interest in this connection are three investigations of the compression of a rubber sphere of diameter 20~mm (Table~\ref{tab:sphere}). In all three the authors attribute the axial load measurements to Tatara~\cite{Tatara1989}.

\begin{table}[!ht]\reviewtable
\caption{Compression of a rubber sphere between rigid platens to $\Delta/D=0.40$. Material parameters as reported by the respective authors. In all three cases $\nu=0.46$. The plotted curves provide no common measure of the error.}
\label{tab:sphere}
\begin{tabularx}{\linewidth}{@{}>{\raggedright\arraybackslash}p{42mm}LL@{}}
\toprule
Investigation & Material data and calculation & Basis of the comparison \\
\midrule
Gonzalez and Cuiti\~no~\cite{GonzalezCuitino2012}, Fig.~7 & $E=1.85$~MPa. Frictionless platens in the numerical solution & Nonlocal and finite element solutions compared with axial measurements. Hertz underestimates the force \\
Giannis et al.~\cite{Giannis2021_StressMultiContact}, Table~1 and Fig.~4 & $E=1.85$~MPa, $\mu=0.5$. Multiple-contact law with $\beta=1.71$ & Force at maximum closure employed in calibration. Loading path also examined \\
Giannis et al.~\cite{Giannis2023}, Table~1 and Figs.~1--2 & $E=18.5$~MPa, $\mu=0.5$, $\beta=1.71$ listed. DEM, bonded spheres and finite elements & Departure of conventional DEM beyond about $\Delta/D=0.10$. Axial load used to assess refinement \\
\bottomrule
\end{tabularx}
\end{table}

Giannis et al.~\cite{Giannis2023} refer to their earlier work~\cite{Giannis2021_StressMultiContact} for the elastic properties. The listed moduli differ by a factor of ten, which would give precisely the same factor in the Hertz force at a given approach. The values are retained as reported since the input for each curve could not be established unambiguously.

For the sphere restrained in one or both transverse directions, Gonzalez and Cuiti\~no~\cite{GonzalezCuitino2012} compared the lateral reactions from their nonlocal law with finite element solutions (their Fig.~8). Independent Hertz contacts gave zero lateral reaction. A different question can be examined from the free expansion measured by Tatara et al.~\cite{Tatara1991_Part2}. For the specimen tested it can be determined when a wall at a prescribed clearance would first be reached. Whether the same specimens were employed for the two sets of measurements has not been established.

\subsubsection{Compression of an assembly}

Brodu et al.~\cite{Brodu2015} employed five interaction laws for the same packing. The measurements were averaged over the last 15 of 20 cycles, separately for loading and unloading. Replacement of the grains by spheres of equal volume with the same centres of mass gave a small positive platen force at the least compression after equilibration. Friction was assumed fully mobilised.

\begin{table}[!ht]\reviewtable
\caption{Uniaxial compression of 514 hydrogel grains to a strain of 13.4\%, with $E=23.3$~kPa and $\mu=0.03$ in the calculations. Results for the five models are taken from Table~I of Brodu et al.~\cite{Brodu2015}. The asterisk identifies the value employed in calibration.}
\label{tab:packing}
\begin{tabularx}{\linewidth}{@{}Lrrrrr@{}}
\toprule
 & \multicolumn{2}{c}{Platen force} & \multicolumn{1}{c}{Distribution} & \multicolumn{2}{c}{Contact count} \\
\cmidrule(lr){2-3}\cmidrule(lr){4-4}\cmidrule(l){5-6}
Model & $R_{\rm top}$ & $e_F$ (N) & $100d$ & min.\ $e_Z$ & fitted $\tau$ (mN) \\
\midrule
Independent contacts & 0.43 & 3.39 & 7.21 & 0.51 & 2.89 \\
Point force on a sphere & 0.44 & 3.23 & 6.51 & 0.53 & 2.93 \\
Sphere to sphere & 0.70 & 1.82 & 2.57 & 0.34 & 3.35 \\
Elastic half-space & 0.80 & 1.26 & 1.90 & 0.40 & 3.45 \\
Multiple-contact DEM & $1.00^*$ & 0.41 & 0.98 & 0.26 & 4.00 \\
\bottomrule
\end{tabularx}
\par\smallskip\raggedright
$R_{\rm top}$ is the ratio of calculated to measured force at maximum compression. $e_F$ and $e_Z$ are the root mean square errors in platen force and mean contact number respectively. The distribution measure $d$ vanishes for identical distributions. Contacts carrying forces below $\tau$ are excluded in computing $e_Z$.
\end{table}

The reduction of $e_F$ from 3.39 to 0.41~N in Table~\ref{tab:packing} is appreciable. For multiple-contact DEM, however, the coefficient $\gamma$ was adjusted to about 1.19 to reproduce the maximum force. This point enters the error together with the intermediate loads on both branches.

For the two force distributions $p(f)$ and $q(f)$, Brodu et al. employed
\[
 d=-\log\left\langle\int\sqrt{p(f)q(f)}\dd f\right\rangle ,
\]
where the brackets denote averaging over compression levels. Part of the improvement in $d$ may follow from correcting the mean force. A comparison in terms of $f/\langle f\rangle$ with the respective means at each stage would isolate differences in shape.

For the half-space approximation $e_F$ is smaller than for the sphere-to-sphere solution, whilst the minimum $e_Z$ is larger. The thresholds minimising $e_Z$ amount to 29--40\% of the mean force at the least compression~\cite{Brodu2015}. The errors at a common threshold cannot be recovered from the minima.

\subsubsection{Scope of the existing assessments}

In the compression of rubberlike cylinders Vu et al.~\cite{Vu2019_RubberlikeCompaction} measured local deformation by image correlation. In the hydrogel experiments the forces were inferred from the imaged contact geometry~\cite{Brodu2015_MicroscopicForceImaging}. The investigations in Table~\ref{tab:tests} illustrate the distinction between comparison with experiment, numerical verification, a consistency check and a demonstration of the scale of a calculation.

\begin{table}[!ht]\reviewtable
\caption{Examples of the assessment of a particle description. The use of a measured quantity in fitting is indicated where established. In the absence of this information the independence of the comparison remains undetermined.}
\label{tab:tests}
\begin{tabularx}{\linewidth}{@{}>{\raggedright\arraybackslash}p{30mm}LLL@{}}
\toprule
Investigation & Problem and inputs & Basis of comparison & Result or limitation \\
\midrule
Gonzalez and Cuiti\~no~\cite{GonzalezCuitino2012} & Sphere with transverse restraints & Finite element solution for the lateral reaction, Fig.~8 & First contact at a positive gap untested \\
Giannis et al.~\cite{Giannis2023} & Bonded sphere, $\Delta/D\leq0.40$ & Axial force on refining the discretisation, Fig.~2 & Error in lateral expansion undetermined \\
Brodu et al.~\cite{Brodu2015} & 514 grains, peak load fitted for one model & Measured platen force over the cycle, Table~\ref{tab:packing} & $e_F=3.39$~N for independent contacts and 0.41~N for multiple-contact DEM \\
Vu et al.~\cite{Vu2019_RubberlikeCompaction} & Rubberlike cylinders, frictional contact & Local deformation measured by image correlation & Particle deformation assessed separately from the applied load \\
Zunker et al.~\cite{Zunker2025} & Cellulose in an 8~mm die, wall friction fitted to ejection & Measured radial stress on unloading & 15~MPa measured. Similar residual calculated, exact difference undetermined \\
Rojek et al.~\cite{Rojek2021} & Bonded spheres, specified bond stiffnesses & Assembly Poisson's ratio for bonded and rigid grains, Figs.~22 and 24 & Difference depends on both $E_p$ and $\nu_p$ \\
Henzel and Karapiperis~\cite{Henzel2026} & 27 spheres, mode from one sphere & Wall force from the same solution & Consistency check under the assumed symmetry \\
Zhang et al.~\cite{Zhang2026Bonded} & Rod under its own weight, modulus specified independently & Analytical slope of the normalised extension curve & Accuracy of local indentation cannot be inferred \\
Li et al.~\cite{Li2026} & Compaction of 10,000 spheres & Demonstration of scale & Solid fraction of 0.95 attained. Pore connectivity untested \\
Lippke et al.~\cite{Lippke2025} & Graphite anode, drying and calendering & Measured thickness after recovery & Further compression above about 5~MPa practically irreversible for these coatings \\
\bottomrule
\end{tabularx}
\end{table}

For the bonded rod the analytical solution is independent of the network. For the 27 spheres the mode and the comparison force follow from the same single-sphere solution. Agreement in the latter case tests the implementation under the assumed symmetry. The relative accuracy of the methods in predicting first lateral contact for a prescribed positive clearance cannot be established from these comparisons.

In die compaction the pressure--density curve may itself be employed to determine the parameters. Zunker et al.~\cite{Zunker2025} selected inter-particle friction with reference to loading and wall friction to reproduce the ejection force for Avicel PH102. A more discriminating observation is the decrease in radial stress from 147 to about 15~MPa on unloading. A similar residual value was obtained numerically, although the particle stresses were averaged over the tablet and the measurements over two readings at the die wall.

\subsection{Accuracy and computational cost}
\label{sec:cost}

For $n_c$ contacts a direct summation over the other contacts entails $n_c(n_c-1)$ contributions per update. With $m$ common amplitudes the projection and recovery each require of order $mn_c$ operations, in addition to the solution for the amplitudes (Table~\ref{tab:cost}).

\begin{table}[!ht]
\reviewtable
\caption{Some contributions to the work per particle. $n_c$ is the number of contacts, $m$ the number of modes and $n_b$ the number of boundary displacement components. The estimates exclude the initial search for neighbours.}
\label{tab:cost}
\begin{tabularx}{\linewidth}{@{}>{\raggedright\arraybackslash}p{34mm}LL@{}}
\toprule
Representation & Evaluation at given contacts & Additional consideration \\
\midrule
Rigid, independent laws & $n_c$ contact updates & A stiff contact may restrict the step \\
A. Continuum & Element and contact integration or application of a boundary operator & A fully populated boundary matrix requires order $n_b^2$ entries \\
B. Interaction laws & $n_c(n_c-1)$ terms in a direct summation using influence coefficients & Number of iterations for interacting loads \\
C1. Homogeneous strain & One stress sum over $n_c$ contacts for an average strain & Update of the geometry and possible re-evaluation of forces \\
C2. Generalised modes & Order $mn_c$ each for projection and recovery & Internal solution and highest retained frequency \\
C3. Bonded networks & Constituent interactions and updates of active bonds & Light constituents and surface resolution \\
C4. Shape energies & Updates of boundary features and volume or area constraints & Small features and stiff constraints \\
\bottomrule
\end{tabularx}
\end{table}

For undamped linearised equations integrated by the explicit central difference scheme, the limiting time step is
\begin{equation}
 \Delta t_{\rm crit}=2/\omega_{\max},
\end{equation}
where $\omega_{\max}$ is the highest angular frequency of the assembly. A light constituent, a stiff contact or a high-frequency mode may determine the step for the whole calculation.

Cost should therefore be compared for the same physical duration and accuracy, including preparation, search, number of steps and iterations, peak storage and hardware. The studies considered here do not permit such a ranking. In particular, the number of physical grains alone can be misleading. A calculation with 500 constituents in each of 1000 bonded grains involves as many constituent motions as a calculation with half a million independent spheres, in addition to the evaluation of the internal forces.

\subsection{Accuracy required for a specified prediction}

\label{sec:selection}

A calibration based on a single quantity can be tested against further observations, as the silo in Fig.~\ref{fig:granular}a illustrates. In addition to the discharge rate, Pong\'o et al.~\cite{Pongo2021} followed the normal force exerted on the bottom of the silo. At low friction their simulations indicated an appreciably higher pressure above the outlet for the soft grains than for the hard ones. The pressure decreased as the soft grains were discharged. Thus, even if a change of friction were sufficient to reproduce the rate at one filling height, the variation of the rate and of the bottom reaction with height would provide two further comparisons.

The sensitivity of a prediction to the contact stiffness can be examined directly. In a column collapse~\cite{Lajeunesse2005} the normal stiffness $k_n$ can be doubled at fixed restitution, friction and rolling and twisting parameters, and the ratio $|L(2k_n)-L(k_n)|/L(2k_n)$ for the runout $L$ can be compared with the prescribed accuracy and the scatter between packings. The test may then be repeated on further increasing $k_n$. Insensitivity of the runout to the stiffness gives little information on the force between two grains during collapse.

For wave propagation the same increase of stiffness would alter the quantity to be predicted. Here the tangent stiffness about the loaded state is required. For Hertz contact the two ratios $a/R^*$ and $\delta/R^*$ are related by $(a/R^*)^2=\delta/R^*$. A low value of either ratio is quite compatible with an appreciable change of wave speed on changing the confining pressure.
Table~\ref{tab:selection} gives examples of further quantities to be examined. For microgels, passage through an opening smaller than the particle~\cite{Aguiar2019} and the pore sizes in a filter cake~\cite{Linkhorst2019} involve different constraints on the same material.

\begin{table}[!ht]\reviewtable
\caption{Quantities to be examined for a specified prediction. Numerical values refer to individual studies. For runout, wave velocity, direct impact and microgel filtration the comparisons are suggested tests from which no numerical limit is inferred here. The condition for first lateral contact is geometrical.}
\label{tab:selection}
\begin{tabularx}{\linewidth}{@{}>{\raggedright\arraybackslash}p{34mm}LL@{}}
\toprule
Prediction & Quantity or range examined & Further assessment \\
\midrule
Silo discharge & Rate at a given filling height & Variation of rate and bottom reaction with height~\cite{Pongo2021} \\
Runout $L$ & $\delta_{\max}/D$ and relative change of $L$ on doubling $k_n$ & Compare with the prescribed tolerance and scatter between packings \\
Wave velocity & $p/E^*$ and wavelength relative to grain size & Check incremental stiffness and dispersion at the pressures and wavelengths required \\
Axial force & Strains of 1, 3 and 5\% for $\nu=0.30$~\cite{Constandinou2022} & Hertz and finite element forces differ by 3.8, 8.0 and 11.0\%, respectively \\
First lateral contact & $u_r/g_0=1$ for $g_0>0$ & Relate the permissible error in closure to the slope of $u_r(\Delta)$ \\
Die compaction & Residual to maximum radial stress about 0.10~\cite{Zunker2025} & Examine unloading separately from the axial loading curve \\
Electrode transport & Porosity from 55 to 34\%~\cite{Manju2025} & Measure directional transport at the same recovered thickness \\
Direct impact & Restitution at a specified velocity & Compare vibration at separation and repeat at another velocity \\
Microgel filtration & Passage of a particle through a constriction & Examine the pore sizes in a filter cake under pressure \\
\bottomrule
\end{tabularx}
\end{table}

The accuracy required of the lateral displacement of the sphere in Fig.~\ref{fig:clearance} is now considered. For a total closure $\Delta$, the approach at each platen is $w=\Delta/2$. On substituting the corresponding Hertz force into the average strain approximation in Eq.~\eqref{eq:equator} and putting $u_r=g_0$ at first touch, the following estimate is obtained:
\begin{equation}
 \frac{u_r}{R}\simeq\frac{2\nu}{\pi(1-\nu^2)}
            \left(\frac{\Delta}{D}\right)^{3/2},\qquad
 \frac{\Delta_*}{D}\simeq\left[\frac{\pi(1-\nu^2)}{2\nu}
                         \frac{g_0}{R}\right]^{2/3},\quad \nu>0 .
 \label{eq:clearance-estimate}
\end{equation}
The Hertz force is employed solely to estimate the average stress. No further shortening is added to the Hertz approach. The contact region is assumed small compared with the sphere, and the displacement at the equator is estimated from the transverse strain averaged over the sphere.

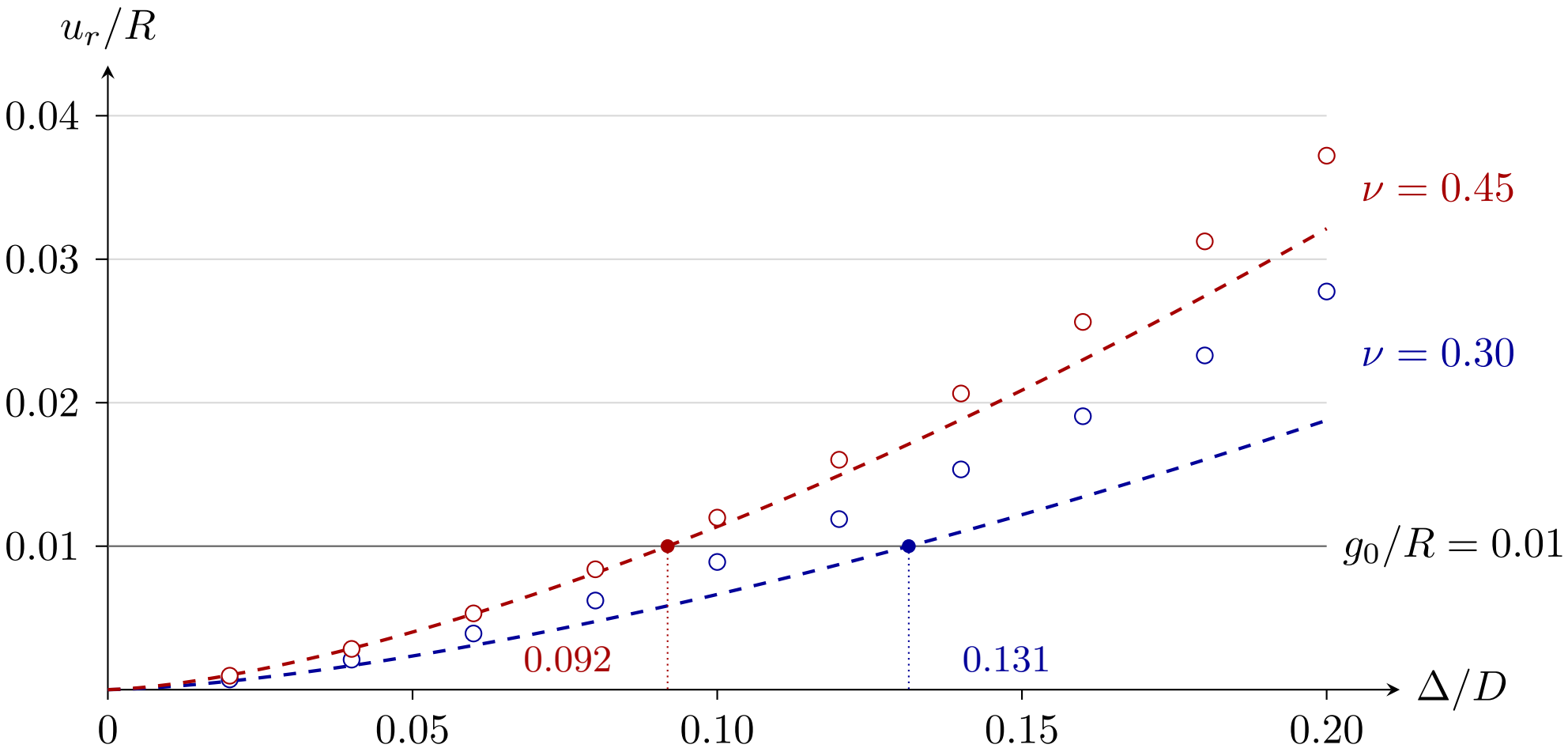
\begin{figure}[!ht]
\centering
\begin{tikzpicture}[x=5.1mm,y=12mm,>=stealth,font=\small]
\foreach \y in {1,2,3,4}{
  \draw[black!15] (0,\y)--(20,\y);
  \draw (0,\y)--(-.2,\y) node[left] {$0.0\y$};}
\foreach \x/\val in {0/0,5/0.05,10/0.10,15/0.15,20/0.20}{
  \draw (\x,0)--(\x,-.07) node[below] {$\val$};}
\draw[->] (0,0)--(21.2,0) node[right] {$\Delta/D$};
\draw[->] (0,0)--(0,4.35) node[above] {$u_r/R$};
\draw[black!60] (0,1)--(20,1) node[right,black] {$g_0/R=0.01$};
\foreach \v/\xx/\col in {0.30/13.142965/blue!60!black,0.45/9.185272/red!65!black}{
 \draw[\col,thick,dashed,domain=0:20,samples=81,variable=\t]
    plot (\t,{2*\v*\t*sqrt(\t)/(10*pi*(1-\v*\v))});
 \draw[\col,densely dotted] (\xx,1)--(\xx,0);
 \fill[\col] (\xx,1) circle (1.65pt);}
\node[blue!60!black,fill=white,inner sep=1.2pt,font=\footnotesize] at (14.75,.21) {0.131};
\node[red!65!black,fill=white,inner sep=1.2pt,font=\footnotesize] at (7.55,.21) {0.092};
\foreach \x/\y in {2/0.0714, 4/0.2094, 6/0.3915, 8/0.6212, 10/0.8900, 12/1.1886, 14/1.5350, 16/1.9056, 18/2.3293, 20/2.7748}{\draw[blue!60!black,fill=white] (\x,\y) circle (1.9pt);}
\foreach \x/\y in {2/0.0972, 4/0.2841, 6/0.5316, 8/0.8389, 10/1.1991, 12/1.6024, 14/2.0641, 16/2.5628, 18/3.1243, 20/3.7216}{\draw[red!65!black,fill=white] (\x,\y) circle (1.9pt);}
\node[right,blue!60!black] at (20.3,2.35) {$\nu=0.30$};
\node[right,red!65!black] at (20.3,3.50) {$\nu=0.45$};
\end{tikzpicture}
\caption{Lateral displacement of a freely expanding sphere. Broken curves: estimate from Eq.~\eqref{eq:clearance-estimate}. Open symbols: preliminary finite element calculation. The dots mark the estimated closures $\Delta_*/D$ for $g_0/R=0.01$. Both refer to the unconfined problem.}
\label{fig:onset}
\end{figure}

For $g_0/R=0.01$ the estimated values of $\Delta_*/D$ are 0.131 and 0.092 for $\nu=0.30$ and 0.45 respectively (Fig.~\ref{fig:onset}). Since $a/R=\sqrt{\Delta/D}$ in the Hertz approximation, the corresponding contact radii are already about 0.36 and 0.30 times the radius of the sphere. For $\nu=0.30$ and $g_0/R=0.02$ the estimated closure is $0.209D$, outside the interval $0\leq\Delta/D\leq0.20$ considered here.

A preliminary finite element calculation of the free expansion, with the neo-Hookean material defined in Section~\ref{sec:benchmarks}, indicates that for $\nu=0.30$ and $g_0/R=0.02$ the wall would be reached at about $0.165D$, within the interval considered. For $\nu=0.30$ the estimate is late by 18 to 27\% for the three clearances considered. For $\nu=0.45$ the differences are at most about 6\%, and for the smallest clearance the difference is smaller than the change between the two meshes employed. Both assumptions of Eq.~\eqref{eq:clearance-estimate}, a small contact region and an averaged transverse strain, contribute to the difference.

\begin{samepage}
Suppose that the greatest permissible error in the closure at first touch is $\epsilon D$. For a known clearance and a simple crossing, it follows from Eq.~\eqref{eq:onset-error} that, to first order,
\[
 \frac{|e_r(\Delta_*)|}{D}\ \leq\ \epsilon\, |u'_r(\Delta_*)| .
\]
To illustrate the sensitivity analytically, Eq.~\eqref{eq:clearance-estimate} is used for both the closure and the slope. For $g_0/R=0.01$ and $\nu=0.30$, $g_0=0.005D$ and $\Delta_*\simeq0.1314D$. Hence $u'_r(\Delta_*)=3g_0/(2\Delta_*)\simeq0.0571$. If the closure is required to within one thousandth of the diameter, the permissible error in the lateral displacement is only $5.7\times10^{-5}D$, or about 1.14\% of the clearance. For a sphere of diameter 20~mm this amounts to 1.14~\textmu{}m.

An error in the clearance itself enters in the same way. If the clearance is overestimated by $e_g$, the numerator $-e_r$ in Eq.~\eqref{eq:onset-error} becomes $e_g-e_r$ to first order. An error of 1.14~\textmu{}m in positioning the wall alone would therefore account for the whole allowance. The predicted closure is thus sensitive to a displacement which, in many other applications, could be neglected altogether.
\end{samepage}

Sangr\'os Gim\'enez et al.~\cite{SangrosGimenez2019} employed an elastoplastic contact law for the active particles and bonds for the additive--binder matrix. For the graphite anodes of Lippke et al.~\cite{Lippke2025}, the stress of about 5~MPa in Table~\ref{tab:tests} applies to the coating. It cannot be interpreted as a particle yield stress. In a separate study Manju et al.~\cite{Manju2025} found that the ratio of through-plane to in-plane tortuosity increased from 1.9 to 3.1 as porosity decreased from 55 to 34\%.

Whether reorientation of the graphite flakes alone accounts for the change in directional tortuosity remains to be established. Measurement of the orientations and directional transport properties on the same coating at a specified recovered thickness is suggested. At matched thickness, calculations with rigid and deformable flakes could then be compared for the same binder response. Unstructured electrodes~\cite{Hille2022} avoid the additional change in pore geometry due to laser treatment. The narrowest passage controlling transport may be far removed from the region of greatest deformation.

In selecting a particle description, it is therefore necessary to establish which changes in the contact forces and in the geometry of the assembly can affect the quantity to be predicted.

\section{Outstanding challenges and future perspectives}
\label{sec:challenges}

The assessment of Sections~\ref{sec:continuum}--\ref{sec:comparison} is summarised first, and the outstanding problems which follow from it are then considered in turn.

\subsection{Advantages and limitations of the existing approaches}
\label{sec:summary}

\begin{table}[!ht]\reviewtable
\caption{Principal advantages and limitations of the classes of description. The entries summarise the assessments in Sections~\ref{sec:continuum}--\ref{sec:comparison}.}
\label{tab:summary}
\begin{tabularx}{\linewidth}{@{}>{\raggedright\arraybackslash}p{28mm}LL@{}}
\toprule
Class & Principal advantages & Principal limitations \\
\midrule
A. Continuum & Contact tractions and free-surface displacements follow from a common boundary value problem. General material laws admitted. Reference solutions possible & Reference accuracy requires verified resolution and contact enforcement. Cost of resolving moving contact patches on every grain. Remeshing at large distortion for some discretisations \\
B. Interaction laws & No independent deformation coordinates. Rigid-body coordinates retained. An effective geometry may enter the contact search & Independent laws cannot respond to other loads. Influence-coefficient forms may require iteration. Free-surface displacement available only where evaluated \\
C1. Homogeneous strain & Few additional variables. Overall shape and inertia follow directly. Large distortion admitted geometrically & No flat patch on an initially curved surface, so that a truncation or local compliance is an additional approximation. Validity of a small-strain material law at large distortion \\
C2. Generalised modes & Any deformation within the retained space, including bending. An operator reusable where geometry, material and linearisation permit. Variational formulations available & Error depends on how well the retained space represents the response for the load and the output point. A local indentation requires many modes or a local law. A basis for each distinct shape \\
C3. Bonded networks & Contact algorithms for spheres retained for exposed constituents, or a separate surface mesh. Large distortion and breakage accommodated within existing codes & Identification of bond parameters. Many constituents and a small time step. Whether the calibration of bulk elasticity controls surface roughness and local indentation \\
C4. Shape energies & Direct control of area or volume, perimeter and curvature. Suited to highly deformable or hollow particles & A prescribed area or volume does not determine the shear stiffness of the interior. Correspondence with a solid grain not established \\
\bottomrule
\end{tabularx}
\end{table}

Each class in Table~\ref{tab:summary} offers advantages which the others lack. For the packing of 514 grains, the errors in the platen force can be compared directly (Table~\ref{tab:packing}). No corresponding comparison is available in the investigations examined for the closure at which a prescribed lateral clearance is first taken up. Even when the displacement at a given surface point can be calculated accurately, the point of closest approach to a deforming neighbour has still to be located. There are thus two separate requirements on a reduced particle description. One concerns the mechanical approximation to the displacement. The other concerns the use made of this approximation in following the evolution of the assembly.

The limitations summarised in Table~\ref{tab:summary} point to five outstanding problems. The first concerns the resolution of the particle surface required to obtain both the local indentation and the remote displacement (Section~\ref{sec:resolution}). The second arises when contacts move, merge or separate, and when the material history has to follow the material rather than the pair of particles (Section~\ref{sec:moving}). The third concerns the material response and internal inertia, since several formulations retain linear elasticity at large strain or determine their parameters from the measurements later used for comparison (Section~\ref{sec:material}). The fourth is the cost of large assemblies, to which the number of constituents, the bases for distinct shapes and the unequal work per grain all contribute (Section~\ref{sec:assemblies}). The fifth is the lack of independent assessment of the location of a new contact (Section~\ref{sec:benchmarks}).

\subsection{Required resolution of the particle surface}
\label{sec:resolution}

In an assembly the loaded regions of a particle, and even their number, are generally unknown. If they remained fixed, the responses of a linearly elastic particle to a set of equilibrated loads could be superposed. Furthermore, a displacement small enough to be neglected in determining the axial force may exceed the clearance at the equator.

For a change in the direction of diametral compression of a sphere, the new solution can be obtained by rotating the old one, provided that the positions at which the displacements are evaluated are also transformed. For an irregular grain the rotated solution may no longer satisfy the boundary conditions. In selecting a reduced set of functions~\cite{Balajewicz2016,Henzel2026}, it would be of interest to determine how many are required to reproduce the free surface displacements for loading directions excluded from the selection. A different number may be required for the contact areas.

An additional difficulty concerns the indentation to be supplied locally. For nested conforming spaces the elastic work associated with the residual compliance in Eq.~\eqref{eq:residual} cannot increase upon enrichment, for given loads. Individual off-diagonal entries need not vary monotonically. A local correction fitted under diametral compression may consequently be in error under combined loading. The estimation of the remaining compliance as the loaded regions change remains to be resolved.

Three routes are being pursued: recovering the response from boundary variables (Section~\ref{sec:bem}), evaluating an influence function at a prospective contact, and supplementing global modes with local functions. Spectral boundary representations have been developed for spherical inclusions and cavities~\cite{Sadraie2007}.

In the enriched spectral discrete element method or eS-DEM, outlined in Chapter~8 of the  monograph~\cite{Feng2026GCM}, the elastic displacement of each grain is represented by a small number of global modes, spherical harmonics for a sphere and eigenfunctions of the elastic boundary operator in general, supplemented by local functions attached to the active contact patches. The rigid motion is retained as in conventional DEM, and the global and local amplitudes enter one energy, from which the contact forces and the coupling among the contacts of a grain follow. In the classification of Fig.~\ref{fig:classes} the method belongs to class C2, with local functions as in Section~\ref{sec:residual}. To avoid counting twice the deformation common to the two parts, the projection of the local functions onto the retained global space in the elastic energy inner product is subtracted. This removes the component of the local functions already represented by the retained modes for the prescribed patches. For approximate local functions, such as those of a half-space, the remaining local response is itself approximate. This construction concerns stiffness. It neither diagonalises the mass in general nor determines the accuracy with which a particular indentation is reproduced. The latter requires a comparison with a more fully resolved solution. The preparation and updating of the local functions, especially for non-spherical grains, have to be included in the cost of such a comparison.

\subsection{Moving contacts and material history}
\label{sec:moving}

In local laws the history of a contact is attached to the pair of particles (Section~\ref{sec:rigid}), and local functions may be attached to a patch whose position changes (Section~\ref{sec:residual}), whereas the material history belongs to the material itself. 
A local approximation attached to a contact can be considerably more economical than a refinement of the whole surface. There is, however, an important distinction between a function attached to a material point and one attached to the current position of a contact. In rolling, the contact may traverse a substantial part of the surface while the relative tangential velocity of the two contacting material points is instantaneously zero.

For illustration, let one term of a displacement approximation in material coordinates be $q(t)\boldsymbol{\phi}(\vect X,\vect s(t))$, where $\vect s$ specifies the position of the centre of a loaded patch on the reference surface. Its material time derivative is
\begin{equation}
 \dot q\boldsymbol{\phi}
 +q\frac{\partial\boldsymbol{\phi}}{\partial\vect s}\dot{\vect s}.
 \label{eq:moving}
\end{equation}
The second term is absent for a fixed basis. A further term arises if the size of the patch is also employed in defining the function. The consequences for the contact velocity, frictional work and internal kinetic energy need to be examined when the functions are updated.

The merging of two previously distinct contact regions~\cite{AgarwalGonzalez2018} presents a related difficulty. A load can be transferred continuously from one part of the surface to another while the number of patches changes discontinuously. The computed resultant and moment should be insensitive to an arbitrary subdivision of a single pressure distribution. For a material possessing memory, the history of each affected material region must also be preserved.

For a receding viscoelastic contact the history of the loaded area enters the solution~\cite{Ting1966}. With partial slip~\cite{Mindlin1953} or adhesion~\cite{Johnson1971_SurfaceEnergy}, the boundaries of the sticking, sliding and adhering regions may all move. A history attached to a pair of grains alone gives little indication of the state of a region subsequently loaded by a third grain.

\subsection{Material response and internal inertia}
\label{sec:material}

For a sphere against a rigid plane the Hertz curve determines only $E/(1-\nu^2)$. Any admissible pair giving this combination reproduces the same curve. A measurement of the lateral expansion provides additional information. If the expansion is used to determine $\nu$, its subsequent reproduction is of little value as an independent test. The reaction after lateral restraint might then be employed.

For a bonded network, elastic coefficients may be obtained by equating strain energies~\cite{Qu2022}. On refining the network, changing these coefficients according to a previously established dependence on resolution is quite different from fitting them afresh to each experiment. Only in the former case can the calculation be made in advance of the measurement.

For a rubber particle the increase in stiffness due to confinement has to be distinguished from that due to the strain dependence of the material response at large stretches~\cite{Gent1996}. The two contributions can be examined by varying the lateral restraint for the same independently determined material law. In elastoplasticity, even if a consistent tangent~\cite{Simo1985} is available, the transfer of the material state on changing the approximation remains to be examined.

In a densely compressed assembly of rubber particles, a small error in the volume of each particle can represent a considerable proportion of the remaining void space. For a specimen of current volume $V$ containing non-interpenetrating grains of volumes $V_i$, an error $\Delta V_i$ in each grain volume, at fixed $V$, gives
\begin{equation}
 \frac{\Delta V_{\rm void}}{V_{\rm void}}
 =-\frac{\sum_i\Delta V_i}{V-\sum_i V_i}.
 \label{eq:void-error}
\end{equation}
The accuracy with which near-incompressibility is satisfied is therefore of particular significance. Imposing a constant total volume on each grain still permits compensating local changes in volume. Whether these are acceptable depends on the local stresses and surface displacements required.

The duration of a collision relative to the time taken by an elastic wave to traverse a particle provides a first indication of the importance of internal inertia. Even in a perfectly elastic collision, part of the relative translational kinetic energy may be transferred to internal vibration~\cite{Hunter1957,Murakami2014}. A central collision of two initially unstrained, non-vibrating elastic spheres is considered in the absence of dissipation and adhesion. If $m^*$ is the reduced mass, $v_0$ the initial relative speed and $e$ the coefficient of restitution, conservation of energy gives, at separation,
\begin{equation}
 \tfrac12 m^* v_0^2(1-e^2)=E_{\rm vib},
 \label{eq:vibration}
\end{equation}
where $E_{\rm vib}$ is the internal kinetic and elastic energy of the two spheres. Symmetry precludes rigid-body rotation, so that the whole reduction in relative translational kinetic energy appears as $E_{\rm vib}$.

If the whole loss in relative translational kinetic energy has been attributed to a dashpot, retaining the same dashpot on introducing internal modes may account twice for part of the loss. It is suggested that the energy of vibration at separation be calculated first without the dashpot, that any numerical dissipation be recorded separately and that the test be repeated at a different velocity.

For non-central impact the coupling with rotation in Eq.~\eqref{eq:kinetic} has also to be considered. If modes are added or removed during impact, the changes in momentum and energy due to the transfer of displacement and velocity should be determined before any loss is attributed to material damping.

\subsection{Large assemblies}
\label{sec:assemblies}

The cubic metre of grains of diameter 1~mm considered in Section~\ref{sec:granular} contains some $1.15\times10^9$ grains. If each grain were represented by 500 bonded spheres as in the example in Section~\ref{sec:cost}, the number of constituent spheres would be $5.75\times10^{11}$. A further increase in the work may arise from the reduction in the time step necessitated by the internal vibrations. In comparing the scale of DEM calculations~\cite{Nishiura2019,Dosta2020,Li2026}, the numbers of grains and of constituents per grain should therefore be given separately.

For identical elastic grains a single operator referred to the particle axes may suffice. With individually scanned grains a separate operator may have to be stored for each distinct shape. Furthermore, two subdomains containing the same numbers of grains and contacts may require quite different amounts of work if only a few heavily loaded grains require a refined description. The cost of transferring the operators and redistributing the grains between processors as the loading changes should then be included.

\subsection{Independent assessment}
\label{sec:benchmarks}

The confined sphere calculations~\cite{GonzalezCuitino2012,AgarwalGonzalez2018} and the measurements of lateral expansion~\cite{Tatara1991_Part2} suggest a simple extension. The positive clearance considered in Section~\ref{sec:selection} is introduced. The closure at first touch can then be determined twice, from free expansion and from the change of contact conditions in the confined calculation. Agreement provides a check on the implementation before a reference solution is available.

A homogeneous isotropic sphere of radius $R$ is taken, with strain energy per unit reference volume
\begin{equation}
 \Psi=\frac{G}{2}\left(\mathop{\rm tr}(\vect F\trans\vect F)-3-2\log J\right)
       +\frac{\lambda}{2}(\log J)^2,\qquad J=\det\vect F>0 ,
 \label{eq:benchmark-material}
\end{equation}
where $\vect F=\partial\vect x/\partial\vect X$, $G=E/[2(1+\nu)]$ and $\lambda=E\nu/[(1+\nu)(1-2\nu)]$. The symmetric equilibrium path is followed for $\nu=0.30$ and 0.45, the sphere being compressed between frictionless rigid platens to $\Delta/D=0.20$ with the $y$-direction left free. Without the walls, the greatest current $x$-coordinate minus $R$ is recorded. For each $\nu$ this gives $u_r$ for all three clearances $g_0/R=0.005$, 0.01 and 0.02.

The calculation is repeated with frictionless rigid walls at $x=\pm(R+g_0)$. First touch occurs when $R+g_0-\max x$ first vanishes on the current surface. Subsequent penetration is recorded separately from the closures at which the reaction on one wall reaches $10^{-6}ER^2$ and $10^{-7}ER^2$. The quantities $u_r/R$ in free expansion and $F_z/(ER^2)$ and $F_x/(ER^2)$ under confinement are compared at common closures, together with $e_r/g_0$ and the slope at a simple crossing (Eq.~\eqref{eq:onset-error}). Closures are compared only if both solutions reach the wall, and missed and spurious contacts are distinguished from absence in both calculations.

Suppose that the lateral force is underestimated at a specified closure. This may be due to a delay in establishing contact, to an underestimate of the stiffness after contact or to both. The two effects can be distinguished approximately by plotting the force also against $(\Delta-\Delta_*)/D$, employing the respective closures at first touch. Coincidence of the translated curves would indicate that the principal error in this comparison lies in the location of the contact. It would give no assurance concerning the force at a common platen separation.

A reference calculation should vary mesh resolution, increment and contact enforcement separately and examine locking for $\nu=0.45$. The unconfined part of the test has been calculated in a preliminary form (Fig.~\ref{fig:onset}). The confined part, a refined reference solution and the comparison of different methods remain to be carried out.

For assemblies, local strains measured by image correlation~\cite{Vu2019_RubberlikeCompaction} and forces inferred from hydrogel packings under compression, shear and intrusion~\cite{Bares2020,Bares2020_Data} provide further possibilities. In the electrode comparison of Section~\ref{sec:selection}, the binder content, initial orientation, roll conditions and recovery time would have to be specified.

An important consideration in passing from a single grain to an assembly is the selection of the points at which the displacement is to be evaluated. Between parallel platens a point on the equator of a sphere can be specified beforehand. For an irregular grain even the point of closest approach to a plane may change from one part of the surface to another during loading. A test in which both the loading direction and the prospective neighbour are varied, with the representation of the grain kept unchanged, would be informative in this respect.

An assessment common to the routes of Section~\ref{sec:resolution} would be to determine the parameters from unconfined compression, change the directions and number of loads and predict the new contacts and the subsequent reactions without readjustment.

\section{Concluding remarks}
\label{sec:conclusions}

This review has examined the methods proposed for extending DEM to deformable particles, classified them according to how the deformation of a grain is represented, and assessed them against the information required for a specified prediction. The main conclusions are as follows.

\begin{enumerate}
\item The methods reviewed fall into three groups. Continuum descriptions of individual grains are methods in their own right and supply reference solutions for the two extensions of conventional DEM: interaction laws which account for the other loads on a particle, and descriptions with additional kinematic freedom. The two extensions are closely related, since eliminating the internal variables of an elastic particle in equilibrium yields an interaction law coupling its existing contacts. Such a law, however, need not retain the information on an unloaded part of the surface which is required to locate a new contact.
\item The appropriate description depends on the prediction required. Where the forces at existing contacts and the bulk response are of interest, improvements over independent laws have been reported for enriched interaction laws, often with parameters calibrated on the quantity compared. To locate a new contact, the change in the gap between prospective neighbours has to be determined, for which a correction to the gap may suffice. In a calendered electrode, however, the distribution of the material displaced from the contacts may be required to establish whether adjacent pores remain connected.
\item In the investigations examined, the errors in the calculated platen force could be compared for a given packing. No corresponding comparison of the methods was available for the closure at which a prescribed lateral clearance is first taken up. A displacement small enough to be neglected in calculating the axial force may nevertheless determine whether a lateral contact is formed. In one of the cases considered, the approximate estimate and a preliminary calculation of free expansion give different answers as to whether the wall is reached within the loading interval.
\item The number of degrees of freedom of a grain is a poor guide to computational cost. A law without additional variables may require the simultaneous solution of many contact equations, whereas identical elastic particles may share one operator. A relative advantage can therefore be established only for a given accuracy in the quantity to be predicted.
\item The principal outstanding problems concern the resolution of the surface near and away from the contacts, moving contacts and material history, the material response at large strain, the cost for large assemblies and the lack of independent benchmarks. A particular difficulty is to preserve the accuracy of the surface displacement and the balance of work as contacts move, merge and separate. Several routes are being pursued, including recovery of the surface displacement from boundary operators, nonlocal laws evaluated at prospective contacts, and global modes supplemented by local functions. Their relative merits can be established only by common tests. For a prospective contact, the benchmark proposed here permits the closure at first touch and the subsequent lateral reaction to be examined separately.
\end{enumerate}

The illustrative analysis in this review has concentrated on elastic, frictionless and initially spherical grains, for which the essential difficulties are already apparent. Friction, plasticity, irregular shapes and breakage add further requirements. It is in the processes introduced in Section~\ref{sec:granular}, from the handling of bulk solids to the manufacture of batteries, that the value of a deformable particle description will ultimately be judged.

\smallskip
\noindent\textbf{Declaration of Generative AI Use.} Generative AI assistants were used as supporting tools during manuscript preparation. Their roles included checking mathematical derivations and algebraic steps; identifying possible logical gaps, redundancies and repetition; assisting with language polishing; and checking consistency of terminology, notation, equations and cross-references. They were used as assistants rather than as sources of scientific authority. All mathematical arguments, scientific interpretations, technical decisions and final text were reviewed and determined by me.
\begingroup
\small
\setlength{\parskip}{0pt}
\let\surveybib\thebibliography
\renewcommand{\thebibliography}[1]{\surveybib{#1}\setlength{\itemsep}{0.95pt plus .3pt minus .2pt}\setlength{\parsep}{0pt}}
\urlstyle{same}
\def\surveydoi#1/#2\enddoi{\mbox{#1/}\allowbreak\nolinkurl{#2}}
\bibliographystyle{surveydoi}
\bibliography{references}
\endgroup
\end{document}